# Distinct Superconducting Transitions up to 272 K in Coexisting La–Sc–H Phases

Minsu Choi,[1,*] Chuangheng Ma,[2,*] Soomin Park,[1] Yinggang Song,[2] Zefang Wang,[2] Tianyu Wu,[1] Sun Lei,[1] Young Jay Ryu,[3] Dongzhou Zhang,[3] Vitali Prankapenka,[3] Lin Wang,[4] Hanyu Liu,[2,†] Guangtao Liu,[2,‡] Vasily Minkov,[5,§] Jaeyong Kim[1,¶]

[1] *Department of Physics, Institute for High Pressure, Hanyang University, Seoul, 04763, Republic of Korea*

[2] *Key Laboratory of Material Simulation Methods and Software of Ministry of Education, College of Physics, Jilin University, Changchun 130012, China*

[3] *Center for Advanced Radiation Sources, The University of Chicago, Chicago, Illinois 60637, USA*

[4] *Center for High Pressure Science (CHiPS), State Key Laboratory of Metastable Materials Science and Technology (MMST), Yanshan University, Qinhuangdao 066004, China*

[5] *Max-Planck Institute for Chemistry, 55128 Mainz, Germany*

Hydrogenation of a rapidly quenched, arc-melted $LaSc_2$ alloy at 267 GPa yields coexisting phases assigned to ordered $P6/mmm$–$LaSc_2H_{24}$ and a hydrogen-rich $Fm\bar{3}m$–$La_{1-x}Sc_xH_{10-12}$ solid solution. The sample exhibits a two-step resistive superconducting transition with onsets at 272 and 264 K, both exceeding the $T_c$ of binary La–H at comparable pressures. Over eight months at nominally unchanged pressure, the higher-$T_c$ transition remains stable, whereas the lower-$T_c$ transition decreases to 246 K. These findings highlight the potential of ternary superhydrides for enhancing superconductivity.

*These authors contributed equally to this work

[†]Contact author: hanyuliu@jlu.edu.cn

[‡]Contact author: liuguangtao@jlu.edu.cn

[§]Contact author: v.minkov@mpic.de

[¶]Contact author: kimjy@hanyang.ac.kr

Hydrogen-rich compounds stabilized at high pressures have attracted considerable attention as promising candidates for room-temperature superconductivity. Following Ashcroft´s proposal [1,2], chemical precompression by a host lattice of heavier elements can stabilize hydrogen-rich metallic compounds at pressures substantially lower than those required to metalize pure hydrogen [3,4]. These materials combine high-frequency hydrogen-dominated phonon modes with strong electron-phonon coupling, providing favorable conditions for conventional high-temperature superconductivity [5-7]. This concept has led to the prediction and synthesis of numerous superconducting hydrides, including covalent $H_3S$, with a superconducting transition temperature $T_c \approx 203$ K at pressure $P \approx 150$ GPa [8], and clathrate-like $LaH_{10}$, with a $T_c \approx 250$ K at $P \approx 170$ GPa [9,10]. Other binary hydrides, including $YH_6$, $YH_9$ and $CaH_6$, have also exhibited superconductivity above 200 K [11-15]. Despite these advances, experimentally established superconductivity at or above room temperature remains elusive.

Ternary hydrides offer an additional degree of freedom for enhancing superconductivity through chemical substitution and structural modification [16-18]. Compared with binary compounds, the incorporation of a third element provides greater compositional flexibility, allowing the electronic structure, hydrogen sublattice, and lattice dynamics to be tuned [19]. In particular, changes in charge transfer and hydrogen bonding can stabilize hydrogen-rich structures and modify their electron-phonon coupling. Theoretical studies have predicted exceptionally high $T_c$ values in several ternary hydrides, including $CaYH_{12}$ ($T_c \approx 258$ K at $P \approx 200$ GPa) and $Li_2MgH_{16}$ ($T_c \approx 473$ K at $P \approx 250$ GPa) [16,20]. Experimentally, however, establishing a clear enhancement of $T_c$ relative to the corresponding binary parent hydrides remains challenging.

Among ternary hydrides, the La-Sc-H system is particularly promising because of reports of superconducting transitions approaching room temperature [21-24]. He *et al.* predicted the $P6/mmm$–$LaSc_2H_{24}$ phase, featuring an ordered La–Sc metal sublattice enclosed in interconnected hydrogen cages [21]. First-principles calculations indicated its thermodynamic stability over a broad pressure range of 167–300 GPa and predicted $T_c$ values reaching 331 K at 250 GPa when anharmonic effects are included. Wang *et al.* suggested that Sc incorporation modifies the electronic structure and superconducting gap relative to $LaH_{10}$, potentially enhancing hydrogen metallization and electron-phonon coupling through changes in hydrogen bonding and lattice dynamics [22]. Experimental investigations, however, have yielded partly conflicting results. Semenok *et al*. reported the synthesis of cubic $(La,Sc)H_{12}$ at 196 GPa, with superconducting transition temperature of 244–248 K [25]. They also suggested the possible presence of a $P6/mmm$–$(La,Sc)H_{6-7}$ phase associated with a resistive anomaly near 274 K. Subsequently, Song *et al*. reported the synthesis of $P6/mmm$–$LaSc_2H_{24}$ at 250–260 GPa, with superconducting transitions above 270 K over a pressure range of 195–266 GPa [23]. In contrast, further attempts to reproduce the synthesis of this phase at 250–280 GPa were unsuccessful, and no superconducting transitions were observed between 245 and 300 K [26]. Furthermore, theoretical calculations have suggested the possible formation of additional hydrogen-rich phases, including $Fm\bar{3}m$–$La_2ScH_{36-x}$ phases ($0<x<2$), with predicted $T_c$ values of 261–282 K [24].

These findings highlight the structural complexity of the ternary La–Sc–H system, in which several competing hydrogen-rich phases with potentially distinct superconducting properties may coexist under similar pressure conditions. Establishing the relationship between crystal structure and superconducting behavior is therefore essential for understanding this system. Here, we investigate the high-pressure hydrogenation of a rapidly quenched $LaSc_2$ alloy and identify two coexisting hydrogen-rich phases associated with distinct resistive superconducting transitions at approximately 272 and 264 K. By comparing their structural and superconducting properties with those of binary La–H hydrides, we demonstrate a substantial enhancement of $T_c$ in the ternary La–Sc–H system.

Preparing a homogeneous precursor alloy with the target La:Sc ratio of 1:2 is challenging because of the limited mutual solid solubility of La and Sc at ambient conditions associated with their substantially different atomic radii [27]. Conventional arc melting resulted in segregation into La- and Sc-rich regions, with subsequent hydrogenation yielding resistive transitions characteristic of $LaH_{10}$ (Supplemental Material, Fig. S1). To improve compositional homogeneity, we rapidly quenched an arc-melted $LaSc_2$ alloy by melt spinning onto a Cu wheel rotating at 2000 rpm (Supplemental Material, Figs. S2(a) and S2(b)). Rietveld refinement of its powder XRD pattern revealed two coexisting phases: Sc-like *hcp* ($a$ = 3.3605(15) Å, $c$ = 5.337(2) Å) and La-like *dhcp* ($a$ = 3.712(3) Å, $c$ = 12.013(7) Å) (Supplemental Material, Fig. S2(c)). Their unit cell volumes are approximately 4% larger and 5% smaller than those of pure Sc and La. Assuming a linear interpolation of atomic volumes, these deviations correspond to estimated La and Sc substitution levels of approximately 9% in the Sc-like *hcp* phase and 14% in the La-like *dhcp* phase, respectively. Energy-dispersive X-ray spectroscopy (EDS) mapping revealed no pronounced elemental segregation over an area of $150 \times 150$ $\mu m^2$, indicating compositional homogeneity on the micrometer scale (Supplemental Material, Fig. S3).

A piece of the precursor, approximately 20 μm in lateral size, was loaded into a diamond anvil cell (DAC) equipped with four Pt electrical leads, with ammonia borane as a hydrogen source. The sample was compressed to $P \approx 267$ GPa and laser heated (Supplemental Material, Figs. S4 and S5(a)). Electrical transport measurements were subsequently performed on the same sample over 265 days, complemented by synchrotron XRD measurements, including spatially resolved mapping, over a 90-day period (Supplemental Material).

Figure 1 shows the temperature dependence of the electrical resistance measured using a four-probe van der Pauw configuration (Supplemental Material, Fig. S6). The initial $R(T)$ measured right after synthesis revealed a two-step resistive transition upon warming, with onset temperatures of $T_{c1,onset} \approx 272$ K and $T_{c2,onset} \approx 264$ K (Fig. 1(a)). Subsequent measurements, 136 days after synthesis (Fig 1(b)), confirmed the pronounced two-step transition, with onset temperatures of approximately $T_{c1,onset} \approx 271$ K and $T_{c2,onset} \approx 253$ K upon cooling. Zero resistance was reached along Path 1 within the experimental resolution, whereas Path 2 retained a small residual resistance of approximately 3.5 mΩ down to 230 K, corresponding to a reduction of approximately two orders of magnitude relative to the normal-state value. Upon warming, the two transitions shift to approximately 275 and 258 K, corresponding to thermal hysteresis of 4-5 K. This hysteresis increases substantially as the temperature-sweep rate is raised from 0.1 to 0.3 K $min^{-1}$ (Supplemental Material, Fig. S6), suggesting that it predominantly originates from thermal lag between the sample and the cryostat thermometer rather than from an intrinsic sample property. This effect is consistent with the slow thermal equilibration of the massive DAC assembly and has been investigated separately [28].

The superconducting nature of the observed transitions is further supported by their suppression under applied magnetic fields. Both transitions shift to lower temperatures and broaden with increasing field up to 8 T (Supplemental Material, Table S1, Figs. 1(c) and S7). The upper critical field, $\mu_0 Hc_2$, of the higher-temperature transition was estimated by fitting the low-field transition data using the Werthamer-Helfand-Hohenberg (WHH) and Ginzburg-Landau (GL) models (Fig. 1(d)). Extrapolation to zero temperature yields $\mu_0 Hc_2(0) = 156 \pm 5$ T (WHH) and $111 \pm 4$ T (GL), with an initial slope of approximately $-0.85$ T $K^{-1}$. Both estimates exceed the corresponding values reported for binary La–H superhydrides [9,29]. The lower-temperature transition can be resolved at fields up to 2 T, with its onset temperature decreasing from 254 K at zero field to 247 K at 2 T (Fig. S7).

To identify the structural phases associated with the observed superconducting transitions, synchrotron XRD measurements were performed on the same sample at three synchrotron beamlines over a 90 days period. Figure 2(a) shows the powder XRD pattern collected 14 days after synthesis. Most reflections can be indexed using two coexisting phases: a hexagonal phase ($P6/mmm$, $a$ = 4.833(4) Å, $c$ = 3.338(2) Å) and a cubic phase ($Fm\bar{3}m$, $a$ = 4.904(1) Å). The hexagonal phase is consistent with the predicted structure of $P6/mmm$–$LaSc_2H_{24}$ [21], featuring an $MgB_2$-type metal sublattice, as also reported experimentally [23]. La occupies the 1*b* Wyckoff position (0, 0, 1/2), while Sc occupies the 2*c* positions (1/3, 2/3, 0) and (2/3, 1/3, 0), forming a two-dimensional honeycomb network with alternating La and Sc layers along the $c$ axis. The Rietveld refinement results are summarized in Supplemental Material Table S2. Several unassigned reflections indicate the possible presence of additional minor phase(s).

The coexistence of multiple hydride phases likely reflects the heterogeneous precursor microstructure and local reaction conditions during hydrogenation, and may explain the retention of the residual resistance in Path 2. Importantly, the formation of ordered $P6/mmm$–$LaSc_2H_{24}$ from a rapidly quenched bulk alloy indicates that atomic-scale mixing of La and Sc by co-deposition is not essential for synthesis of this phase. The different synthesis outcomes reported in Ref. [26] may therefore arise from variations in laser-heating conditions, hydrogen availability, or reaction kinetics rather than solely from differences in precursor preparation.

Spatially resolved XRD mapping performed 90 days after synthesis reveals a nonuniform distribution of the two phases across the laser-heated region (Fig. 3; Supplemental Material, Fig. S8). The hexagonal phase is predominantly concentrated between the electrical contacts defining Path 1 (Pt1–Pt2), whereas the cubic phase is more abundant in the central region of the sample, including the area between the contacts defining Path 2 (Pt1–Pt3). This spatial distribution is consistent with the distinct resistive responses measured in the two configurations and provides a structural basis for interpreting the two-step superconducting transition. Local variations in the La:Sc ratio and heating conditions may favor the formation of either the ordered hexagonal phase or a substitutionally disordered cubic phase.

Although hydrogen cannot be directly quantified from our XRD measurements because of weak X-ray scattering of hydrogen, it can be estimated from the refined unit-cell volumes assuming additive atomic volumes of La, Sc, and H. For the hexagonal phase, the number of hydrogen atoms per $LaSc_2$ formula unit is estimated as $n = \frac{V_{cel}-V_{La}-2V_{Sc}}{V_H}$, where $V_{\mathrm{cel}}$ is the refined unit-cell volume and $V_{La}$, $V_{Sc}$, and $V_H$ are the respective atomic volumes. The atomic volume of La was obtained by extrapolating the reported equation of state, whereas those of Sc and H were estimated by linear interpolation and extrapolation, respectively [30-33]. The resulting atomic volumes at 267 GPa are approximately 12.86 $Å^3$, 8.18 $Å^3$, and 1.59 $Å^3$ for La, Sc, and H, respectively. Across the mapped region, the refined volume of the $P6/mmm$ phase ranges from 67.14(3) to 67.64(5) $Å^3$. Within the additive atomic-volume approximation, the estimated hydrogen content ranges from 23.4 to 24.6 atoms per formula unit, consistent with the predicted $LaSc_2H_{24}$ stoichiometry [21]. The refined volumes are also comparable to the theoretically predicted value of 67.5 $Å^3$ at 250 GPa [21] and the experimentally refined value of 68.8 $Å^3$ at 266 GPa [23].

Because the Sc content of the cubic phase cannot be unambiguously determined from our powder XRD data, we independently investigated the pressure dependence of the lattice parameters and $T_c$ of binary $Fm\bar{3}m-\mathrm{LaH}_{10}$ up to 300 GPa (Supplemental Material, Fig. S9 and S10). The refined unit-cell volume of the cubic phase in the La–Sc–H sample ranges from approximately 116.7 to 118.1 $Å^3$ across the mapped region, exceeding that of binary $Fm\bar{3}m-\mathrm{LaH}_{10}$ by approximately 2 % at comparable pressures (Fig. 2(b)). A similar spread in the reported unit-cell volumes of binary $LaH_{10}$ is observed in previous studies at 140–180 GPa [9,10,29,34,35]. Although differences in pressure calibration and systematic experimental uncertainties may contribute to this scatter, variations in hydrogen content may also play a role, consistent with the possible existence of nonstoichiometric $Fm\bar{3}m-\mathrm{LaH}_{10\pm\delta}$ and $P6_3/mmc$–$\mathrm{LaH}_{9+\delta}$[35].

In the ternary system, however, the larger unit-cell volume is particularly noteworthy, because Sc has a smaller atomic volume than La at comparable pressure. Within the additive-volume approximation, substitution of La by Sc would therefore require an increased hydrogen content to account for the observed unit-cell volume. Assuming substitutional disorder of La and Sc on the metal sublattice, changing the La:Sc ratio from 2:1 to 1:2 yields estimated compositions of approximately $La_2ScH_{33.6}$ to $LaSc_2H_{37.2}$, respectively. On this basis, we tentatively assign the cubic phase to a hydrogen-rich $Fm\bar{3}m$-$La_{1-x}Sc_xH_{10-12}$ solid solution.

Several ternary superhydrides have previously been reported to form substitutional solid solutions related to their binary parent structures, including $(La_{1-x}Y_x)H_{10}$, $(La_{1-x}Ce_x)H_{10}$, $(La_{1-x}Ca_x)H_{10}$, and $(La_{1-x}Sc_x)H_{12}$ [25,36-39]. However, these systems, including the previously reported cubic $(La,Sc)H_{12}$ phase [25], have not exhibited a systematic enhancement of $T_c$ relative to binary $Fm\bar{3}m$–$LaH_{10}$ or pronounced differences in their lattice volumes over the investigated pressure ranges (Figs. 2 and 4).

In contrast, the lower-temperature superconducting transition observed here exhibits a substantially higher onset temperature than binary $Fm\bar{3}m$–$LaH_{10}$ at comparable pressures (Fig. 4). Our independent measurements reveal a continuous decrease in $T_c$ of binary $LaH_{10}$ with increasing pressure, from approximately 251 K at 170 GPa to 223 K at 293 GPa (Supplemental Material, Figs. 4 and S10). This trend is consistent with our DFT calculations, which indicate phonon hardening and a reduction in electron-phonon coupling with increasing pressure [40,41]. The lower-temperature transition, with an onset near 263 K, exceeds that of binary $LaH_{10}$ by approximately 31 K at comparable pressures. Although the precise composition of the cubic phase remains undetermined, the combined lattice-volume and superconducting data support its assignment to a Sc-containing $LaH_{10}$-like solid solution.

The temporal evolution of the two superconducting transitions reveals markedly different behavior. While the higher-temperature onset remains nearly unchanged over eight months, the lower-temperature onset decreases progressively from approximately 263 K to 244 K at nominally unchanged pressure (Supplemental Material, Fig. S6). The temporal stability of the higher-temperature transition resembles that previously observed in binary La-H and Y-H superhydrides [42]. In contrast, the progressive suppression of the lower-temperature transition suggests possible changes in hydrogen content or subtle structural distortions of the cubic phase [29].

To explore this possibility, we considered two nonstoichiometric La–H structures that could result from changes in hydrogen content and lattice distortion: orthorhombic *Fmmm*–$LaH_{10.67}$ and tetragonal *I4*–$LaH_{10.8}$. DFT calculations place these structures 21 and 18 meV/atom above the convex hull at 240 GPa, respectively, indicating their metastable character (Supplemental Material, Fig. S11). Their calculated XRD patterns closely resemble that of the undistorted $Fm\bar{3}m$ phase (Supplemental Material, Fig. S12), while their estimated $T_c$ values at 270 GPa are substantially lower, approximately 158–197 K and 109–150 K, respectively (Supplemental Material, Table S4). Although neither structure accounts for the observed transition temperatures, these calculations illustrate the sensitivity of superconductivity to hydrogen stoichiometry and structural distortions. The resolution of our powder XRD data, however, does not allow subtle peak splitting or small structural distortions to be unambiguously resolved.

Based on the combined structural and electrical transport measurements, we tentatively assign the higher-temperature transition near 272 K to $P6/mmm$–$LaSc_2H_{24}$. This assignment is supported by the agreement in unit-cell volumes, despite a difference of approximately 20 K from previously reported transition temperatures for $LaSc_2H_{24}$ [23]. The observed onset also falls within the 270–280 K range estimated in Ref. [26] as the upper limit of $T_c$ for this phase at 250–300 GPa, although it remains below the theoretically predicted value of 331 K [21]. The lower-temperature transition, evolving from 263 to 244 K, is tentatively attributed to the cubic Sc-containing $Fm\bar{3}m$-$La_{1-x}Sc_xH_{10-12}$ phase.

Our findings demonstrate a substantial enhancement of superconducting transition temperatures in the ternary La–Sc–H system relative to binary La–H at comparable pressures. The coexistence of two structurally distinct phases associated with high-temperature superconducting transitions, together with their markedly different temporal evolution, highlights the potential of compositional and structural tuning in ternary superhydrides for achieving superconductivity at temperatures approaching room temperature.

## Acknowledgements

This research was funded by the National Research Foundation of Korea (RS-2022-00143178, RS-2024-00416036, RS-2025-25446099, RS-2026-25483994) and the National Natural Science Foundation of China (12474010). V. S. Minkov acknowledges M.I. Eremets for his longstanding guidance, support and insightful discussions, and expresses gratitude to the Max Planck community for their support and to U. Pöschl for his continuous encouragement. H. Liu is supported by the Scientific Research Innovation Capability Support Project for Young Faculty (ZYGXONJSKYCXNLZCXM-M12). L. Wang is supported by the Natural Science Foundation of China (Grant No. 52288102) and the Ministry of Education Chang Jiang Scholar Professor Program (Grant No. T2022241). High-pressure XRD data were collected at the GSCARS beamlines of the University of Chicago, Center for Advanced Radiation Sources, Advanced Photon Source at Argonne National Laboratory, USA (contract nos. DE-FG02-94ER14466 and DE-AC02-06CH11357) supported by the National Science Foundation (EAR-2223273), and beamline BL15U1 (31124.02.SSRF.BL15U1) with the User Experiment Assist System (31124.02.SSRF.LAB) at the Shanghai Synchrotron Radiation Facility. The authors acknowledge M. I. Eremets, A. P. Drozdov, P. P. Kong and F. Du for their experimental assistance. The authors also acknowledge beamline P02.2 at PETRAIII, DESY (Hamburg,

Germany), a member of the Helmholtz Association HGF, and ID27 (ESRF) for providing synchrotron beamtime.

**Data availability**

The data that support the findings of this article are available upon reasonable request from the authors.

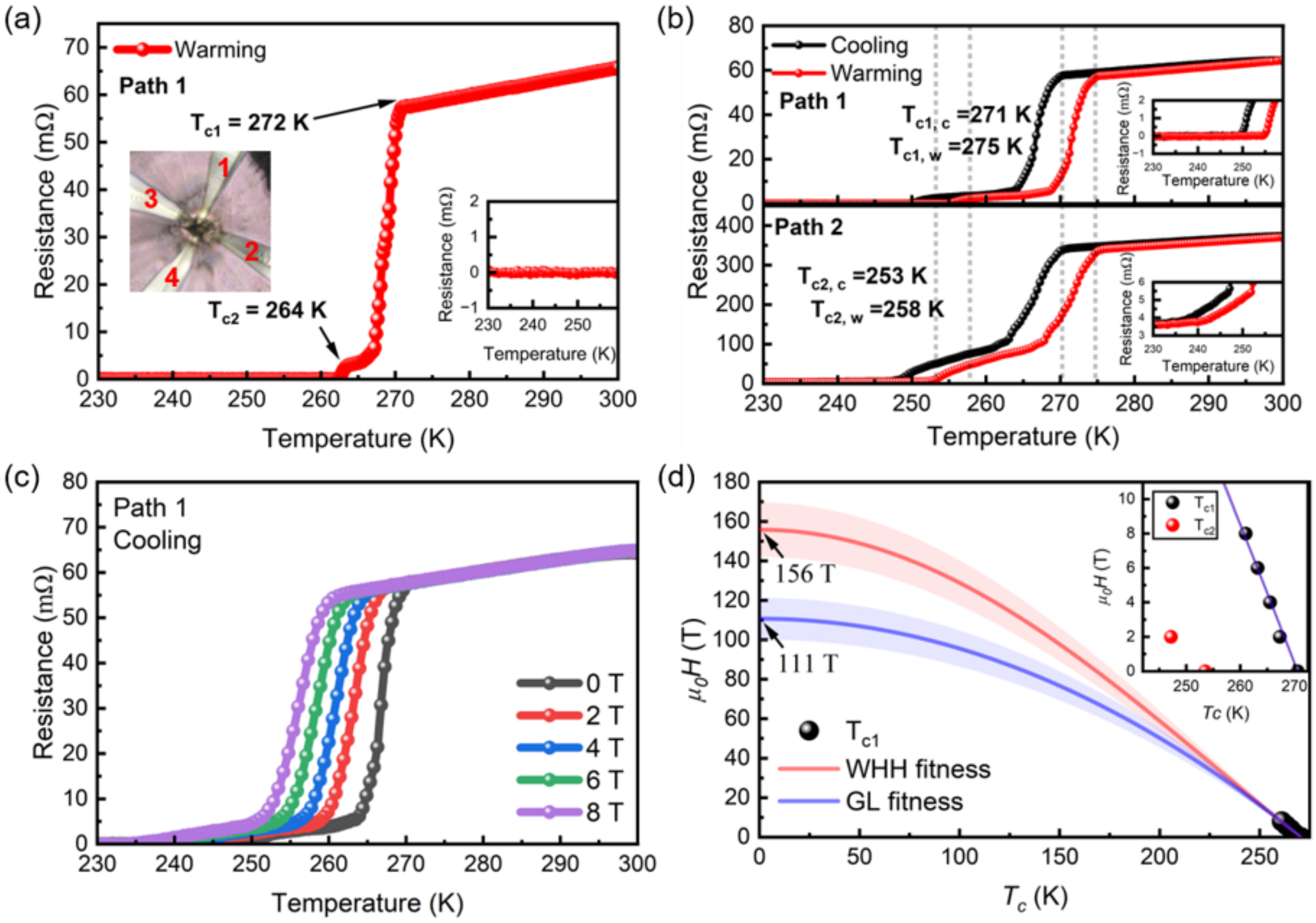

**Figure 1. Superconducting transitions in the La–Sc–H system.** (a) Temperature dependence of the electrical resistance measured along Path 1 upon warming right after synthesis, showing two superconducting transitions with onset temperatures at approximately 271.5 and 264.2 K. The left inset shows an optical image of the sample chamber with four Pt electrodes, while the right inset shows an enlarged view of the low-resistance region. (b) Temperature dependence of the electrical resistance measured along Path 1 and Path 2 upon cooling and warming 136 days after synthesis, revealing two distinct superconducting transitions in both measurement configurations. The insets show enlarged views of the low-resistance regions. (c) Temperature dependence of the electrical resistance measured along Path 1 upon cooling under applied magnetic fields of up to 8 T, 14 days after synthesis, showing progressive suppression of the superconducting transitions with increasing magnetic field. (d) Temperature dependence of the upper critical field, $\mu_0 H_{c2}$, derived from the field-dependent resistance measurements in (c). The red and blue curves represent the Werthamer–Helfand–Hohenberg (WHH) and Ginzburg–Landau (GL) fits, yielding extrapolated zero-temperature upper critical fields of approximately 156 and 111 T, respectively. The light red and blue shaded regions represent the 95% confidence bands of the respective fits. The inset shows an enlarged view of the low-field region.

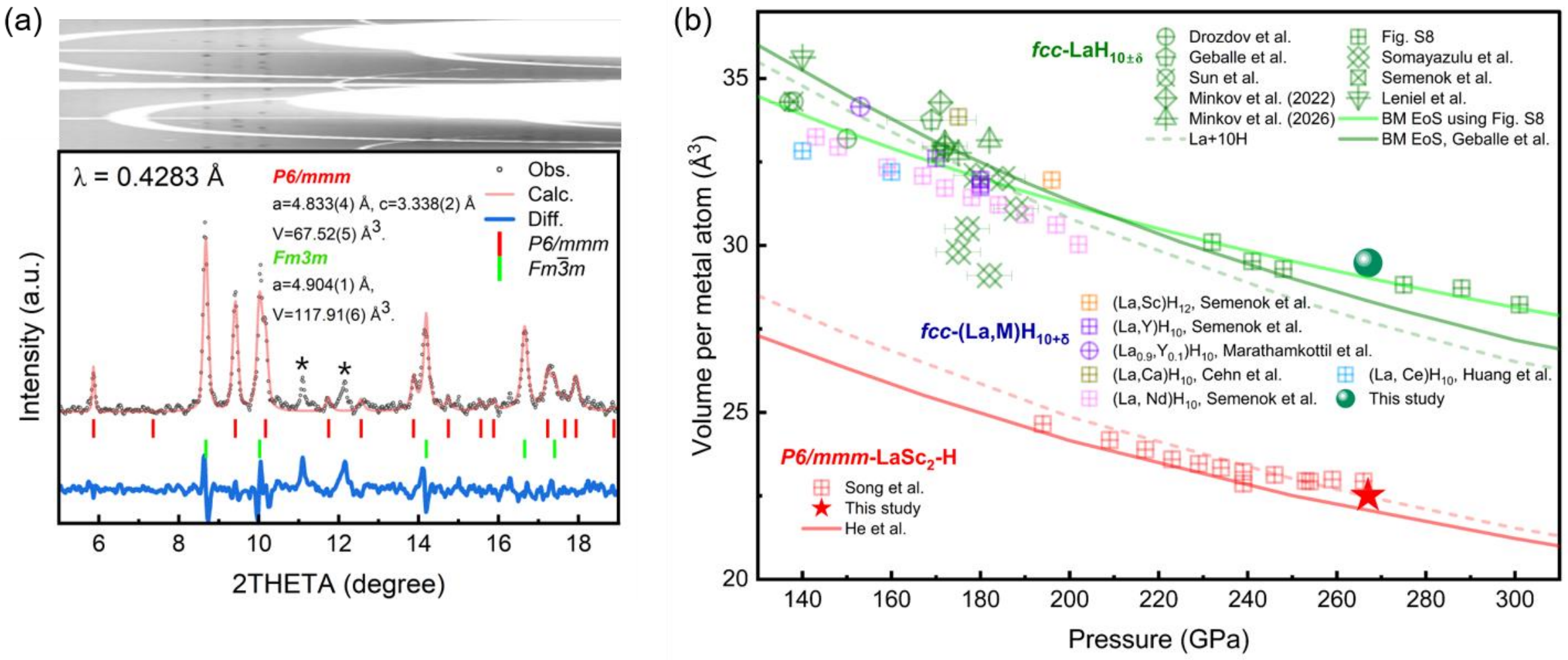

**Figure 2. Structural characterization and pressure-volume relations of La–Sc–H and related La-based hydrides.** (a) Azimuthally unwrapped synchrotron XRD image (top) and integrated XRD pattern with corresponding refinement (bottom) of the laser-heated sample at 267 GPa, collected 32 days after synthesis. The refinement was performed using the *P6/mmm* and $Fm\bar{3}m$ structural models. Open circles represent the experimental data, while the red and blue curves represent the calculated and difference profiles, respectively. The red and green tick marks indicate the Bragg reflection positions of the *P6/mmm* and $Fm\bar{3}m$ phases, respectively. Asterisks denote unidentified reflections. (b) Pressure dependence of the volume per metal atom for the hexagonal and cubic phases, compared with previously reported experimental and theoretical results for La–Sc–H and related La-based hydrides [9,10,21,23,25,29,34-36,38,39,42-45]. The red star and green filled circle represent the experimental volumes obtained in this study. The solid red curve represents the calculated pressure-volume relation of $LaSc_2H_{24}$ reported by He *et al.* [21]. The solid light green curve represents the Birch–Murnaghan equation of state (BM EoS; $V_0 = 50.4 \pm 2.2$ $Å^3$, $B_0 = 159.8 \pm 27.8$ GPa) fitted to the experimental $LaH_{10}$ volumes presented in Fig. S10, whereas the solid dark green curve represents the BM EoS reported by Geballe *et al.* [34]. Dashed red and green curves represent the estimated additive atomic volumes of the corresponding elemental assemblages (La+2Sc+24H and La+10H), normalized per metal atom [30-33].

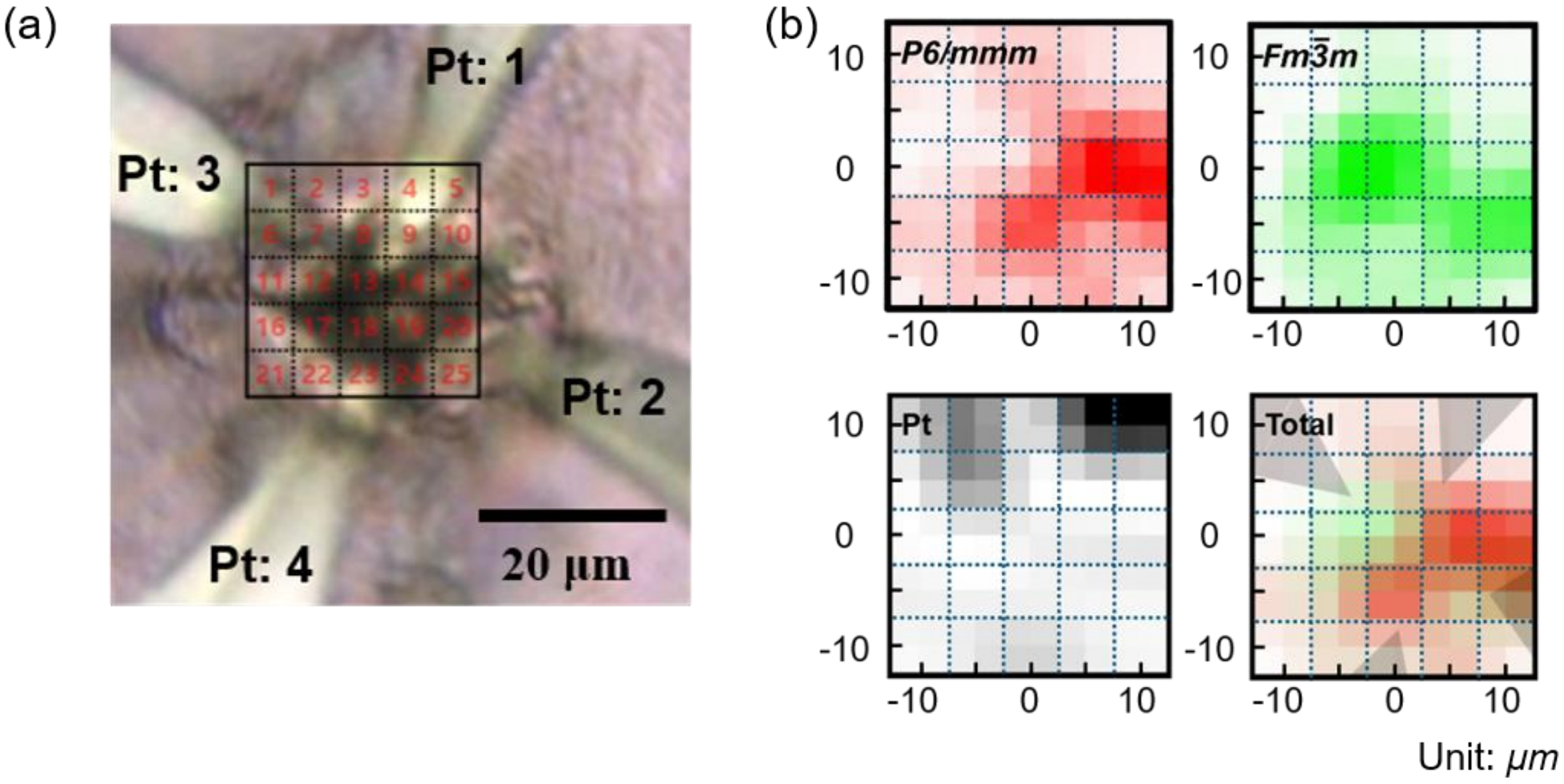

**Figure 3. Spatially resolved XRD mapping of the La–Sc–H compounds.** (a) Optical image of the sample after laser heating, showing the 5 × 5 XRD mapping grid and the four Pt electrodes. The scale bar represents 20 μm. (b) Spatial distribution maps of the *P6/mmm* phase (red), the $Fm\bar{3}m$ phase (green), and Pt (black), together with the combined map (Total) obtained 90 days after synthesis. The maps were constructed from the intensities of the (100) and (101) reflections of the *P6/mmm* phase, the (111) and (200) reflections of the $Fm\bar{3}m$ phase, and the (111) reflection of Pt.

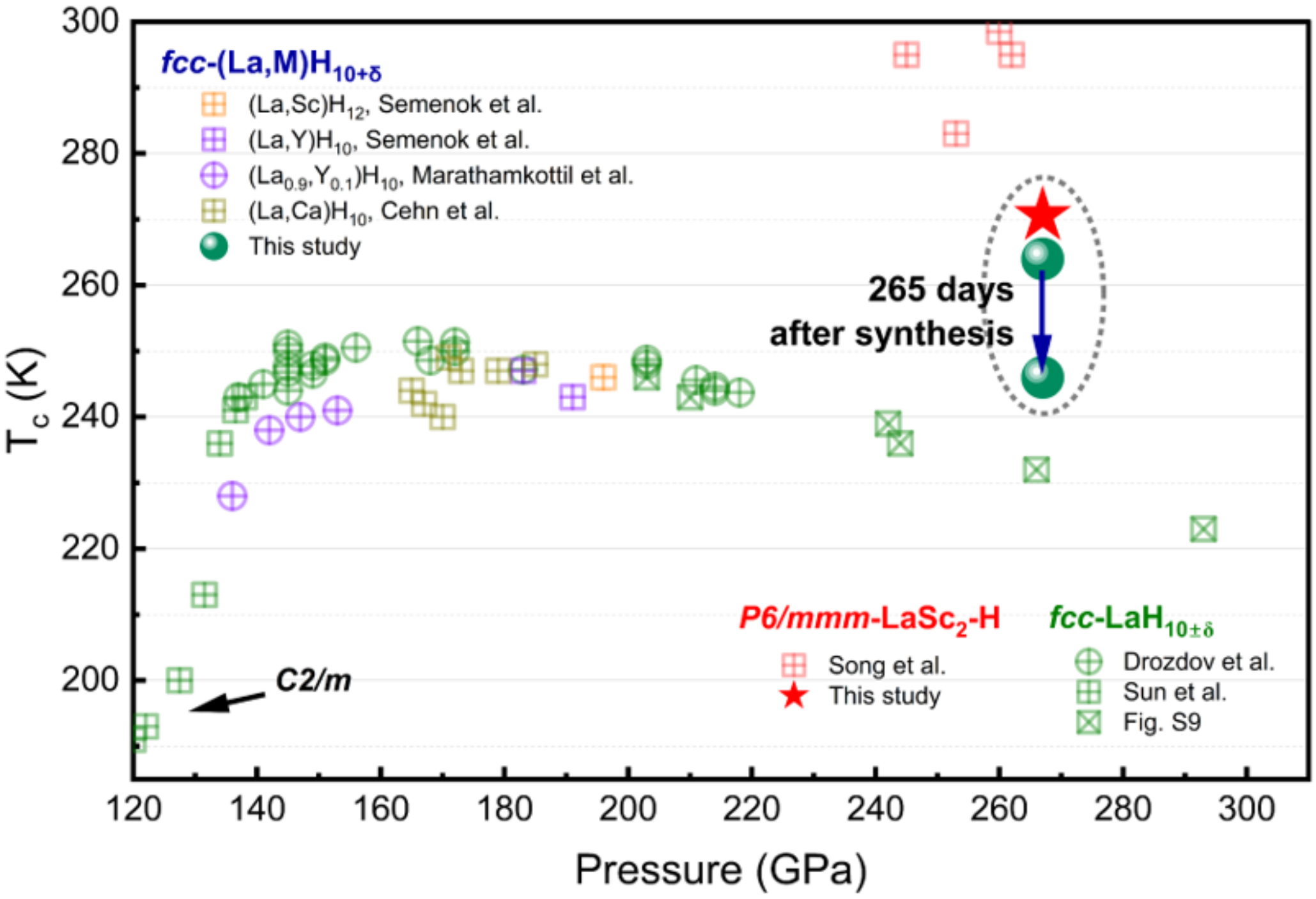

**Figure 4**. **Superconducting transition temperatures of La–Sc–H and related La-based hydrides.** Pressure dependence of the superconducting transition temperature for *fcc*-$(La,M)H_{10+\delta}$, *P6/mmm* $LaSc_2$-H, and *fcc*-$LaH_{10}$ [9,23,25,29,36,38,39]. The red star and green filled circle represent the superconducting transition temperatures obtained in this study for the hexagonal and cubic La–Sc–H phases, respectively, at approximately 267 GPa. The dashed ellipse highlights the results of this study, while the downward blue arrow indicates the decrease in $T_c$ associated with the cubic phase from approximately 264 K to 246 K over 265 days at nominally unchanged pressure. Previously reported experimental and theoretical values are shown for comparison, with different symbols distinguishing the compounds and references.

# Supplemental Material for

# Distinct Superconducting Transitions up to 272 K in Coexisting La–Sc–H Phases

Minsu Choi,[1,*] Chuangheng Ma,[2,*] Soomin Park,[1] Yinggang Song,[2] Zefang Wang,[2] Tianyu Wu,[1] Sun Lei,[1] Young Jay Ryu,[3] Dongzhou Zhang,[3] Vitali Prankapenka,[3] Lin Wang,[4] Hanyu Liu,[2,†] Guangtao Liu,[2,‡] Vasily Minkov,[5,§] Jaeyong Kim[1,¶]

[1]*Department of Physics, Institute for High Pressure, Hanyang University, Seoul, 04763, Republic of Korea*

[2]*Key Laboratory of Material Simulation Methods and Software of Ministry of Education, College of Physics, Jilin University, Changchun 130012, China*

[3]*Center for Advanced Radiation Sources, The University of Chicago, Chicago, Illinois 60637, USA*

[4]*Center for High Pressure Science (CHiPS), State Key Laboratory of Metastable Materials Science and Technology (MMST), Yanshan University, Qinhuangdao 066004, China*

[5]*Max-Planck Institute for Chemistry, 55128 Mainz, Germany*

*These authors contributed equally to this work

[†]Contact author: hanyuliu@jlu.edu.cn

[‡]Contact author: liuguangtao@jlu.edu.cn

[§]Contact author: v.minkov@mpic.de

[¶]Contact author: kimjy@hanyang.ac.kr

## ***Methods***

***Precursor.*** The $LaSc_2$ precursor alloy was prepared from high-purity lanthanum foil (La, 99.9%, 1 mm thick, Thermo Fisher Scientific) and scandium pieces (Sc, 99.9%, Thermo Fisher Scientific). The starting materials were weighed to obtain a nominal La:Sc atomic ratio of 1:2 and handled in an inert-atmosphere glovebox ($O_2$ < 0.01 ppm) to prevent oxidation. The materials were subsequently arc-melted under an argon atmosphere and rapidly quenched using a rotating system operated at 2000 rpm. The phase composition of the alloy was characterized by powder X-ray diffraction (XRD) using Cu Kα radiation (Fig. S1), while its morphology and elemental distribution were examined by scanning electron microscopy (SEM) and energy-dispersive X-ray spectroscopy (EDS). EDS analysis of two regions, each approximately $150 \times 150$ $\mu m^2$ in size, yielded compositions of 35.25 at.% La and 64.75 at.% Sc (area 1) and 35.28 at.% La and 64.72 at.% Sc (area 2), both close to the nominal La:Sc ratio of 1:2 (Fig. S2). Elemental mapping showed the presence of both La and Sc throughout the examined regions, with no obvious segregation at the spatial resolution of the EDS measurements. Combined with the XRD results, these observations suggest that the quenched precursor consists of two hexagonal phases with partial mutual substitution of La and Sc (Fig. S2). The resulting precursor is thus comparable to the two-phase La-Sc alloys used in Ref. [27].

***High-pressure synthesis.*** The $LaSc_2$ precursor was loaded into a diamond anvil cell (DAC) together with ammonia borane ($NH_3BH_3$), which served as both the hydrogen source and the pressure-transmitting medium, and subsequently laser-heated at approximately 270 GPa. Double-sided laser heating was performed using a yttrium aluminum garnet laser (1080 nm) with a laser spot diameter of approximately 10 μm. The temperature was maintained above 1500 K for approximately 1 min by adjusting the laser power. After heating, the pressure at the culet decreased from approximately 270 to 267 GPa (Fig. S5(a)).

For separate experiments on the binary La–H system, small pieces of pure La with lateral dimensions of approximately 5–10 μm were loaded with $NH_3BH_3$ into DAC equipped with diamond anvils with culet diameters of 25-30 μm. The *Fm-3m*-$LaH_{10}$ phase was synthesized by laser heating after compression to pressures above 200 GPa. Selected samples were further compressed after synthesis to investigate the pressure dependence of their structural and superconducting properties.

***Four-probe measurements at high pressure.*** The temperature dependence of the electrical resistance was measured by the four-probe van der Pauw method. Four manually positioned Pt electrodes, approximately 2 μm thick, were placed in direct contact with the sample at the center of the culet. Pt foils attached to the anvil sidewalls were connected to the electrodes, and enamel-coated copper wires provided electrical connections to the external measurement equipment. The initial $R(T)$ measurements were performed using an Acryo TL-1.5K-MS cryogenic system (Physike-Technology Co., Ltd.) upon warming at a rate of 1.3 K $min^{-1}$ with an applied current of 100 μA. All subsequent $R(T)$ measurements were performed using an M81-SSM synchronous source-measure system (Lake Shore Cryotronics, Inc.) in a variable-temperature-insert (VTI) cryostat (Cryomagnetics, Inc.). An alternating current of 1 mA at a frequency of 13.33 Hz was applied, and $R(T)$ data were collected upon cooling and warming at temperature sweep rates of 0.3 K $min^{-1}$ and 0.1 K $min^{-1}$. DACs made of Cu-Be alloy were used for magnetotransport measurements in applied magnetic fields of up to 8 T.

For the $R(T)$ measurements of the La–Sc–H sample performed using the M81-SSM system, the superconducting onset temperatures were defined as the average of the onset temperatures determined upon cooling and warming. The onset temperature of the higher-temperature transition $T_{c1}$, associated with the hexagonal phase, obtained from the initial $R(T)$ measurement agrees within 1 K with the average onset temperature determined from subsequent measurements. Based on this agreement, we define the initial onset temperature of the lower-temperature transition $T_{c2} \approx 264$ K as the highest observed superconducting transition temperature associated with the cubic phase over the course of the temporal study.

***Synchrotron X-ray diffraction measurement.*** High-pressure XRD data were collected at three synchrotron beamlines: 13-BMC ($\lambda = 0.4283$ Å) and 13-IDD ($\lambda = 0.3344$ Å) at the Advanced Photon Source (APS), Argonne National Laboratory. Additional XRD data were recorded at beamline BL15U1 of the Shanghai Synchrotron Radiation Facility (SSRF). An imaging-plate detector (RAXIS-IV; Rigaku) was used to collect the angle-dispersive XRD data. The two-dimensional diffraction images were integrated with DIOPTAS, and structural refinements were performed with GSAS-II [46,47].

***Pressure calibration.*** The pressure determined from the high-frequency edge of the diamond Raman spectrum was 267 GPa [Fig. S12(a)] [48], whereas pressure determined using the equation of state (EoS) of Pt ranged from 262 to 268 GPa across different positions in the sample chamber [Figs. S12(b) and S12(c)] [49].

***Spatially resolved X-ray diffraction mapping.*** At beamline 13-IDD, a monochromatic X-ray beam with a wavelength of 0.3344 Å was focused to a spot size of $1.3 \times 1.3$ $\mu m^2$. XRD mapping was performed over a $5 \times 5$ grid (25 measurement points) with a step size of 5 μm in both directions.

# Contents

**Table S1. Magnetic-field dependence of the superconducting onset temperatures measured upon cooling along Path 1.**

| Magnetic field (T) | $T_{c1}$ (K) | $T_{c2}$ (K) |
| --- | --- | --- |
| 0 | 270.6 | 253.5 |
| 2 | 267.3 | 247.2 |
| 4 | 265.5 | - |
| 6 | 263.2 | - |
| 8 | 261.0 | - |

**Table S2. Crystallographic parameters and refinement statistics obtained from synchrotron powder XRD analysis of the La–Sc–H phases at 267 GPa.** The lattice parameters and unit-cell volumes of the hexagonal ($P6/mmm$) and cubic ($Fm\bar{3}m$) phases were obtained using GSAS-II refinement. The X-ray wavelength is 0.4283 Å. The refinement statistics correspond to the combined two-phase analysis.

| Parameter | Hexagonal phase | Cubic phase |
| --- | --- | --- |
| Structural model | $LaSc_2H_{24}$ | $LaH_{10}$ |
| Space group | $P6/mmm$ | $Fm\bar{3}m$ |
| Wt. fraction | 56 | 44 |
| Wavelength (Å) | 0.4283 | |
| $R_{wp}$ (%) | 0.347 | |
| GOF | 0.18 | |
| Reduced $\chi^2$ | 0.03 | |
| Number of observations | 718 | |
| Number of refined parameters | 5 | |
| $a$ (Å) | 4.833 | 4.904 |
| $b$ (Å) | 4.833 | 4.904 |
| $c$ (Å) | 3.338 | 4.904 |
| $V$ ($Å^3$) | 67.52 | 117.9 |
| Volume per metal atom ($Å^3$) | 22.51 | 29.48 |

| Atomic positions | | | | |
| --- | --- | --- | --- | --- |
| Model | Atom | x | y | Z |
| $LaSc_2H_{24}$ | La | 0 | 0 | 1/2 |
| | Sc | 1/3 | 2/3 | 0 |
| $LaH_{10}$ | La | 0 | 0 | 0 |

**Table S3. Calculated electron–phonon coupling and superconducting properties of $LaH_{10}$.** DFT-calculated electron–phonon coupling constant ($\lambda$), characteristic phonon frequency ($\omega$), superconducting transition temperature ($T_c$), and hydrogen-projected density of states at the Fermi level [DOS(H, $E_F$)] for cubic $LaH_{10}$ ($Fm\bar{3}m$) at 240 and 270 GPa. The $T_c$ values were calculated using Coulomb pseudopotentials ($\mu*$) ranging from 0.13 to 0.20.

| Compound | Pressure (GPa) | $\lambda$ | $\omega$ (K) | $T_c$ (K) [$\mu^*$ = 0.20-0.13] | DOS(H, $E_f$) (states/eV/$Å^3$) |
|---|---|---|---|---|---|
| $LaH_{10}$ $Fm\bar{3}m$ | 240 | 3.51 | 781 | 231-261 | $1.37×10^{-2}$ |
| | 270 | 2.51 | 1012 | 220-253 | $1.30×10^{-2}$ |

**Table S4. Estimated electron–phonon coupling and superconducting properties of La–H hydrides.** Estimated electron–phonon coupling constants ($\lambda$) and superconducting transition temperatures ($T_c$) for $La_5H_{54}$ ($I4$) and $La_3H_{34}$ ($Fmmm$) at 240 and 270 GPa. The coupling constants were estimated from the hydrogen-projected density of states at the Fermi level [DOS(H, $E_F$)], and the $T_c$ ranges correspond to Coulomb pseudopotentials ($\mu^*$) of 0.13–0.20.

| Compound | Pressure (GPa) | $\lambda_{estimated}$ | $\omega$ (K) | $T_{c,estimated}$ (K) [$\mu^*$ = 0.20-0.13] | DOS(H, $E_f$) (states/eV/$Å^3$) |
| --- | --- | --- | --- | --- | --- |
| **$La_5H_{54}$ $I4$** | 240 | 1.89 | | 144-181 | $7.39×10^{-3}$ |
| | 270 | 1.37 | | 109-150 | $7.08×10^{-3}$ |
| **$La_3H_{32}$ $Fmmm$** | 240 | 2.43 | | 182-217 | $9.47×10^{-3}$ |
| | 270 | 1.78 | | 158-197 | $9.22×10^{-3}$ |

# Figure and Figure Caption

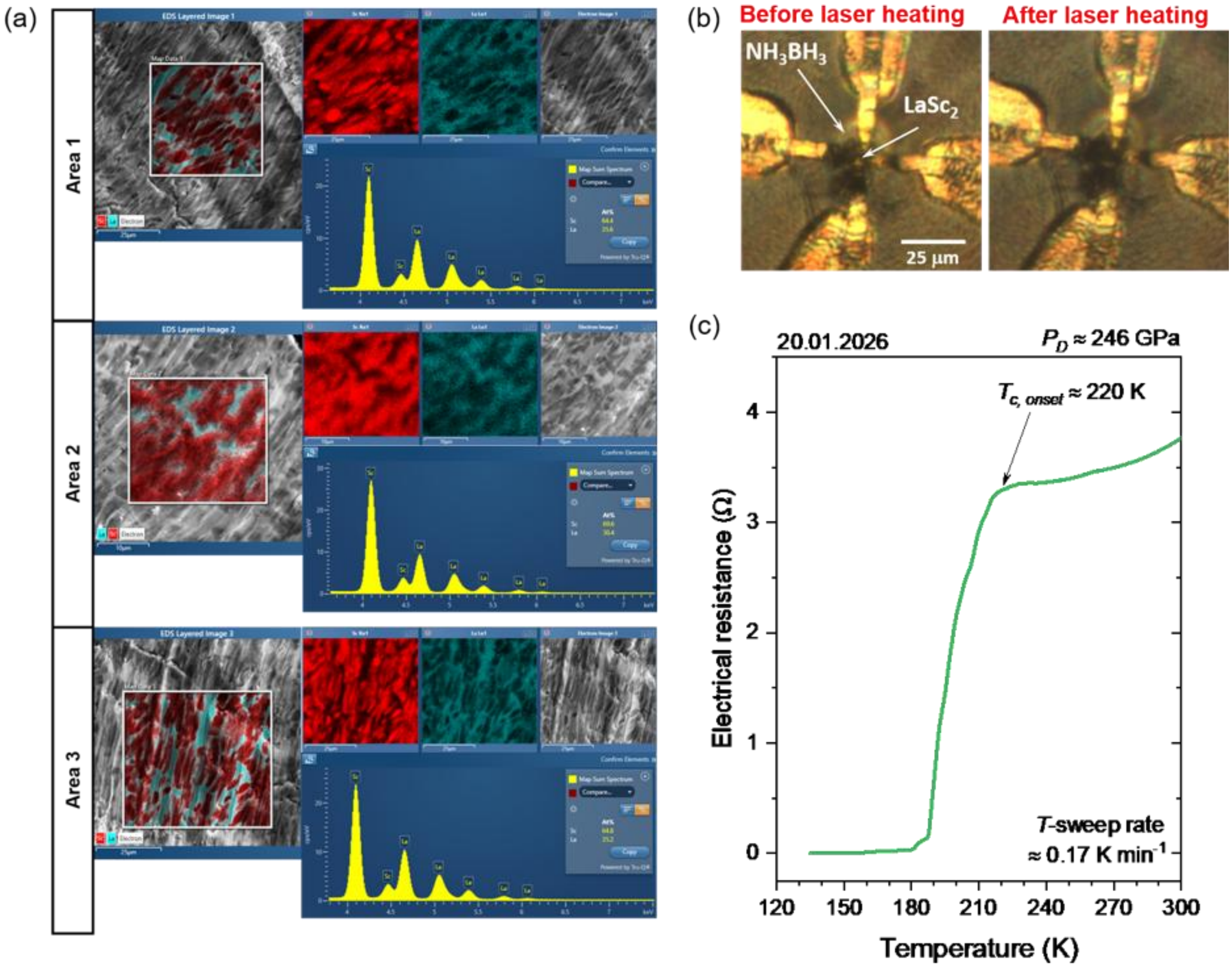

**Figure S1. Elemental characterization of the arc-melted $LaSc_2$ precursor and its superconducting behavior after high-pressure hydrogenation.** (a) Scanning electron microscopy (SEM) images, energy-dispersive X-ray spectroscopy (EDS) elemental maps, and corresponding EDS spectra collected from three regions (Area 1, 2 and 3) of the arc-melted $LaSc_2$ alloy. The elemental maps show the spatial distributions of Sc (red) and La (cyan), revealing compositional inhomogeneity within the precursor despite an overall La:Sc atomic ratio close to the 1:2 composition. (b) Optical images of the sample chamber before and after laser heating, showing the $LaSc_2$ precursor and ammonia borane ($NH_3BH_3$) used as the hydrogen source. (c) Temperature-dependent electrical resistance measured at 246 GPa after laser heating of the arc-melted precursor in the presence of a hydrogen source. A superconducting transition is observed near 220 K.

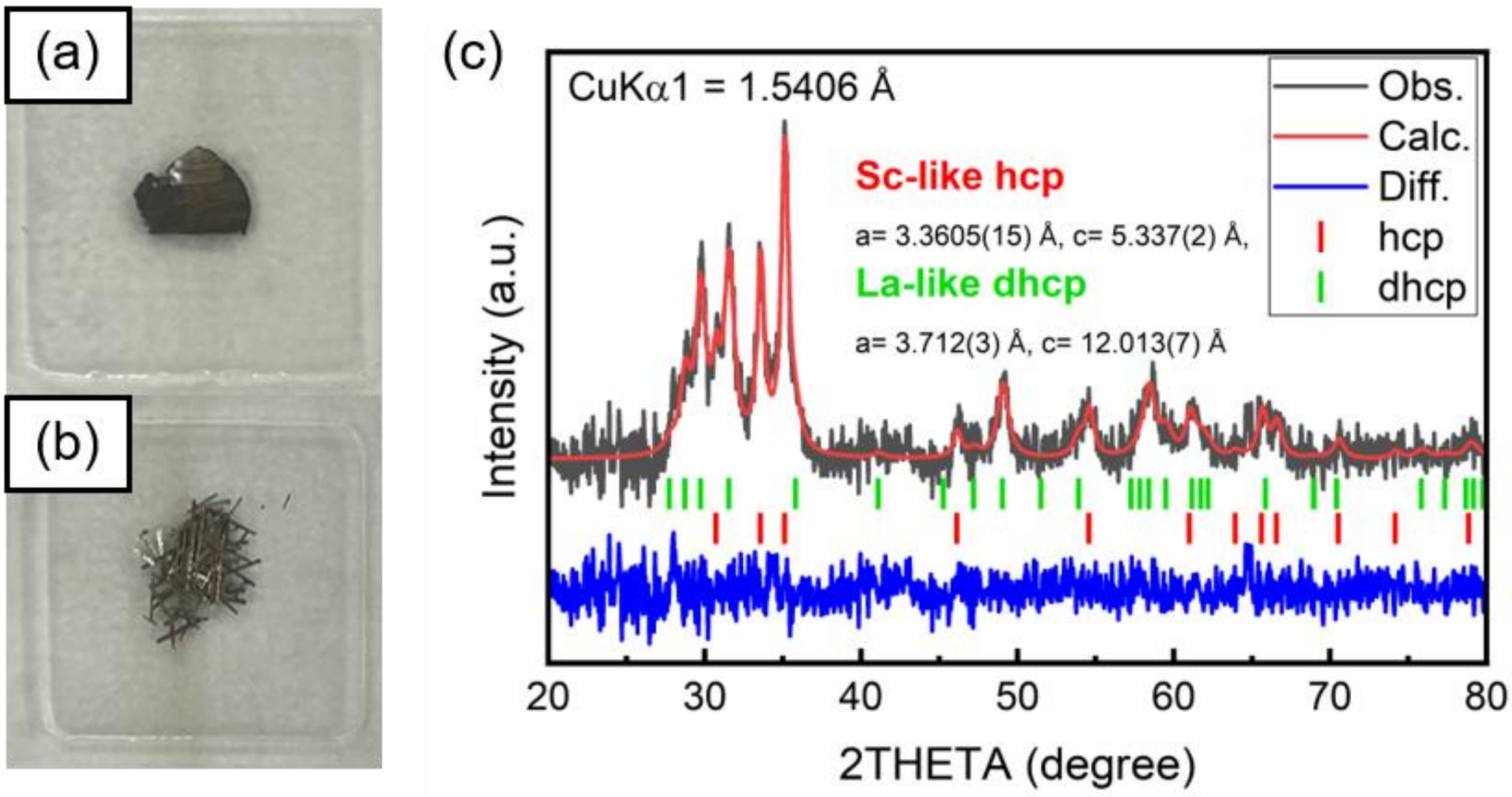

**Figure S2. Preparation and structural characterization of the rapidly quenched $LaSc_2$ alloy.** (a) Photograph of the $LaSc_2$ alloy synthesized by arc melting. (b) Photograph of the rapidly quenched $LaSc_2$ alloy prepared at a rotation speed of 2000 rpm. (c) X-ray diffraction pattern of the rapidly quenched alloy collected using Cu Kα radiation, together with the Rietveld refinement. The pattern reveals the coexistence of Sc-like hexagonal close-packed (*hcp*) and La-like double hexagonal close-packed (*dhcp*) phases. The refinement yielded lattice parameters of $a$ = 3.3605(15) Å and $c$ = 5.337(2) Å for the *hcp* phase and $a$ = 3.712(3) Å and $c$ = 12.013(7).

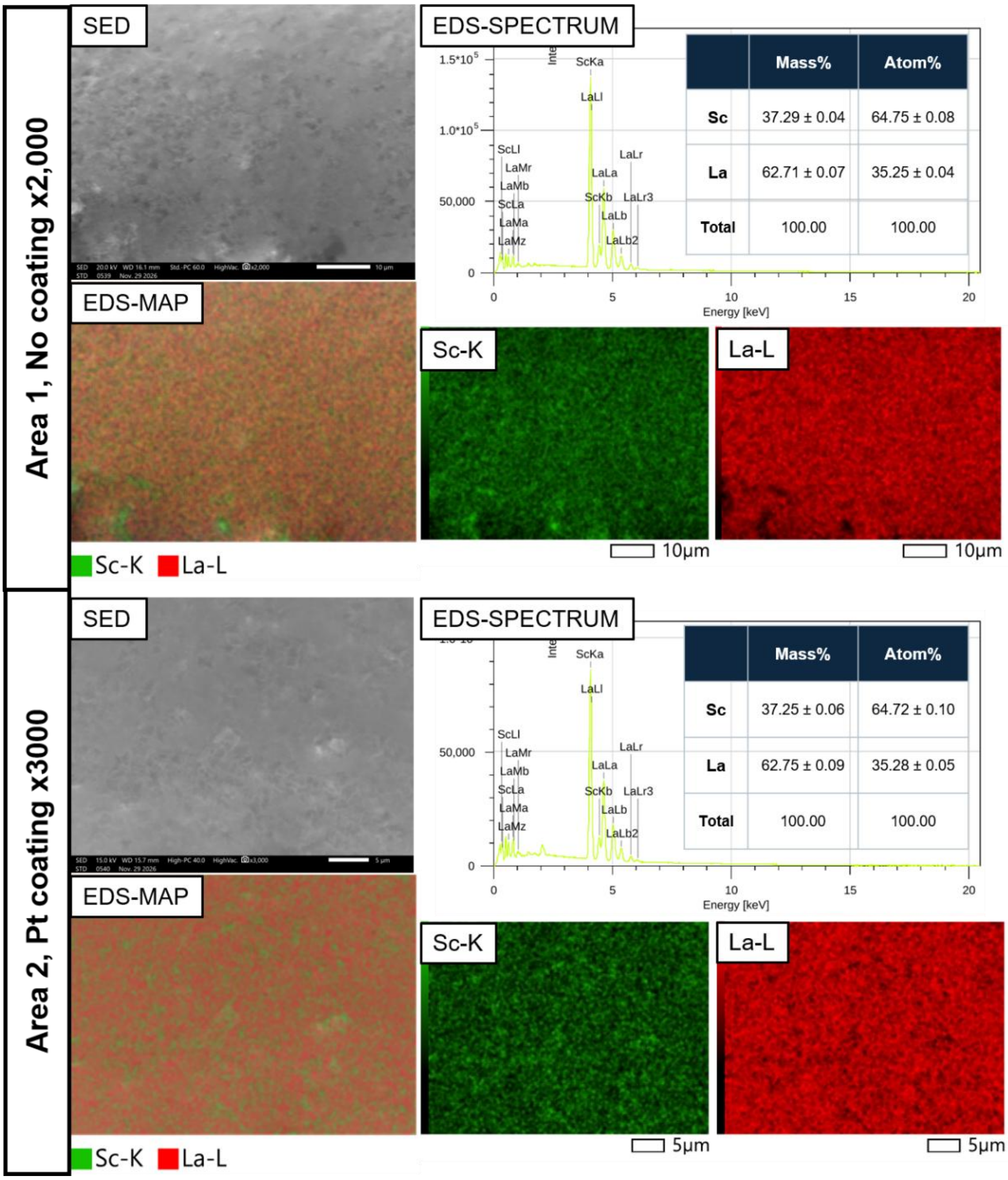

| | Mass% | Atom% |
| --- | --- | --- |
| **Sc** | 37.29 ± 0.04 | 64.75 ± 0.08 |
| **La** | 62.71 ± 0.07 | 35.25 ± 0.04 |
| **Total** | 100.00 | 100.00 |

| | Mass% | Atom% |
| --- | --- | --- |
| **Sc** | 37.25 ± 0.06 | 64.72 ± 0.10 |
| **La** | 62.75 ± 0.09 | 35.28 ± 0.05 |
| **Total** | 100.00 | 100.00 |

**Figure S3. Scanning electron microscopy (SEM) and energy-dispersive X-ray spectroscopy (EDS) characterization of the rapidly quenched $LaSc_2$ alloy.** SEM images, EDS spectra, and elemental distribution maps of La and Sc were obtained from two regions of the synthesized alloy. EDS analyses yielded atomic compositions of 35.25 at.% La and 64.75 at.% Sc in region 1, and 35.28 at.% La and 64.72 at.% Sc in region 2. Both regions exhibit compositions close to the nominal La:Sc atomic ratio of 1:2. The elemental maps show La and Sc broadly distributed throughout the analyzed regions.

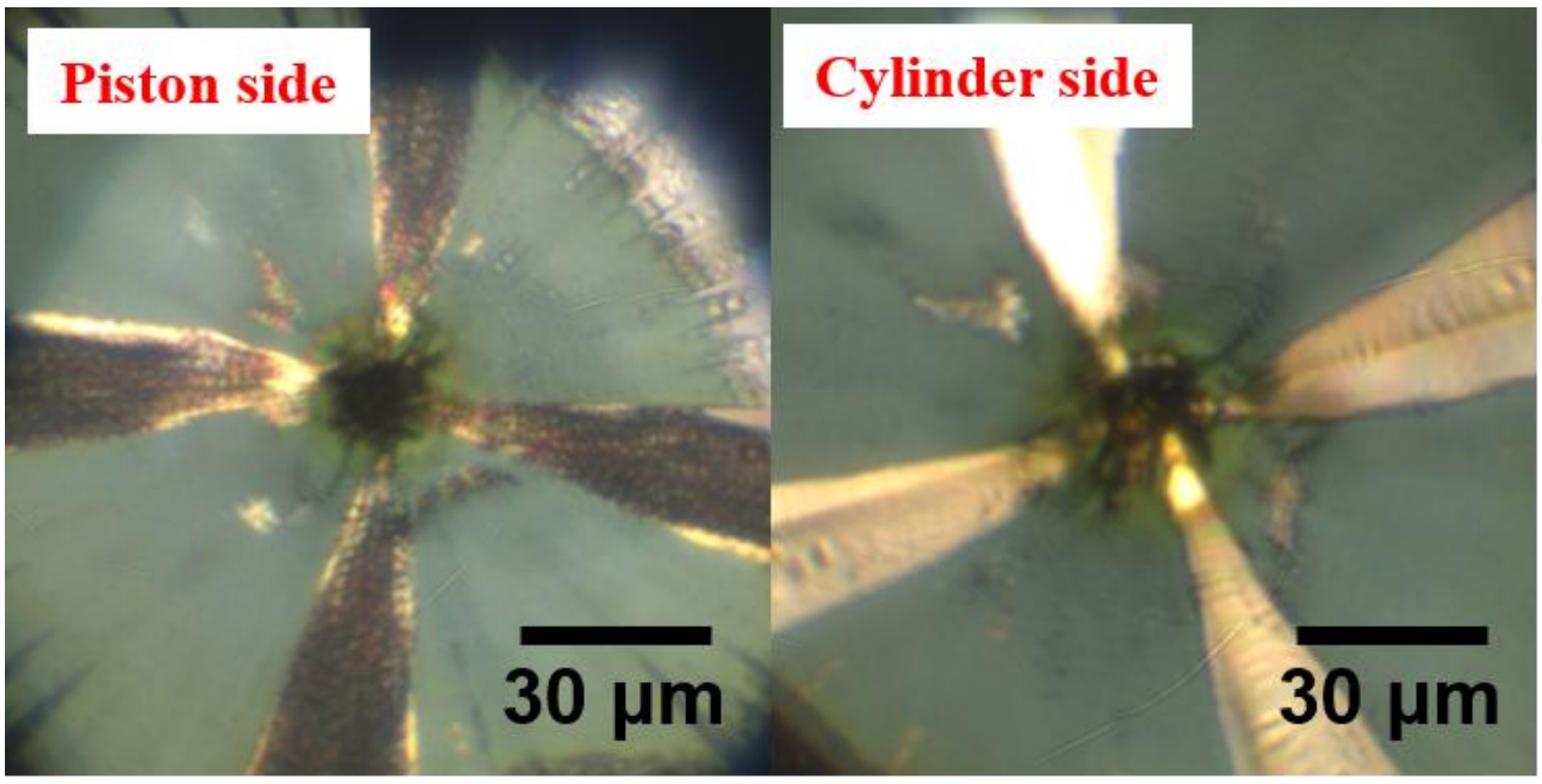

**Figure S4. Optical image of the sample and Pt electrodes in the DAC after laser heating.** The laser-heated sample is located at the center of the sample chamber and is surrounded by ammonia borane, which serves as both the hydrogen source and the pressure-transmitting medium. Four platinum electrodes are arranged around the sample for electrical resistance measurements in the van der Pauw geometry.

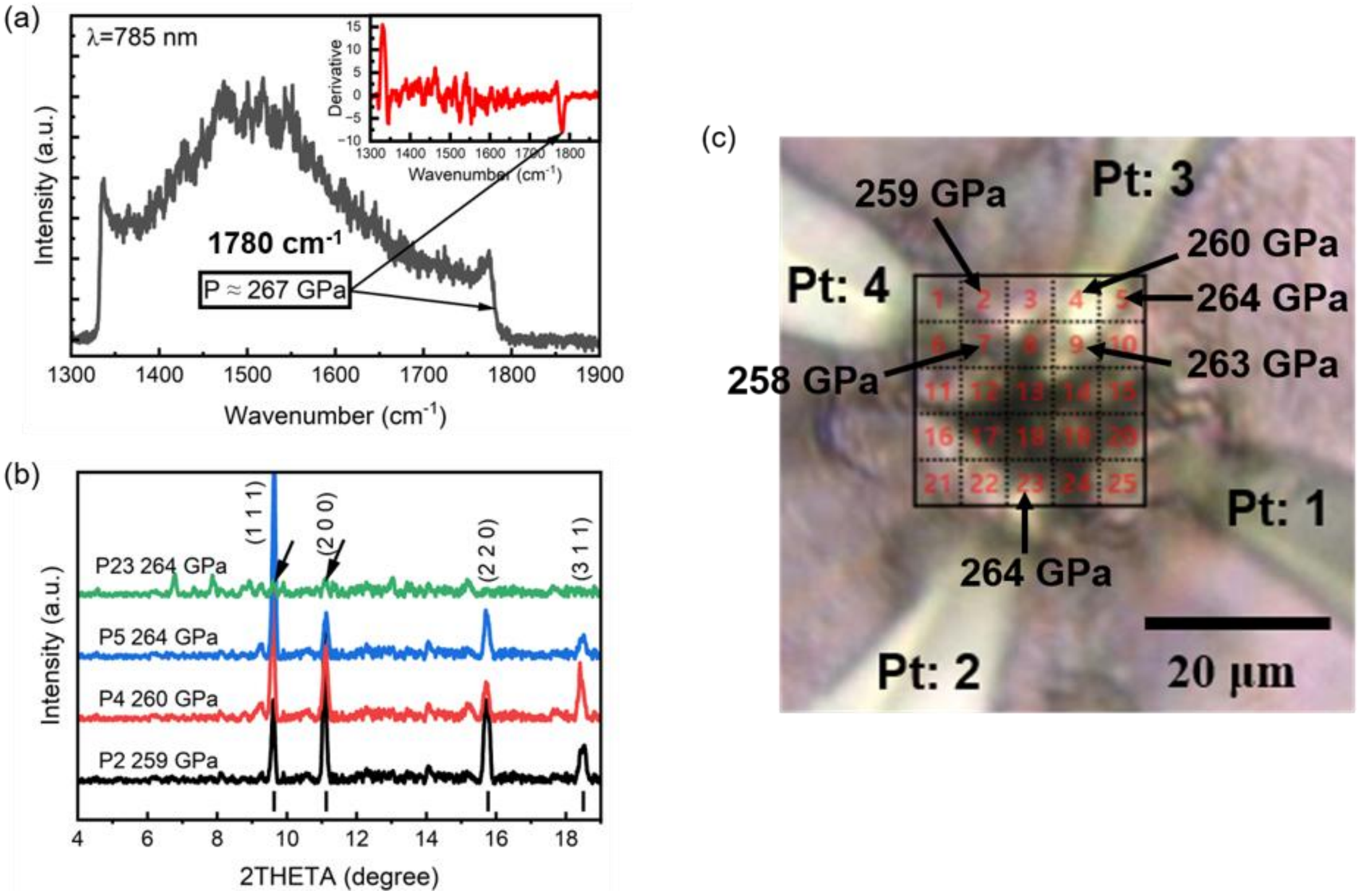

**Figure S5. Pressure determination in the DAC.** (a) Raman spectrum of the diamond anvil measured with 785 nm laser excitation; the high-frequency edge indicates a pressure of 267 GPa [48]. The inset shows the first derivative of the spectrum used to locate the edge. (b) Synchrotron XRD patterns of Pt at several positions, used as a pressure calibrant. The pressures determined from the equation of state of Pt are 258-264 GPa [49]. Black vertical ticks mark the Bragg reflection positions of Pt.

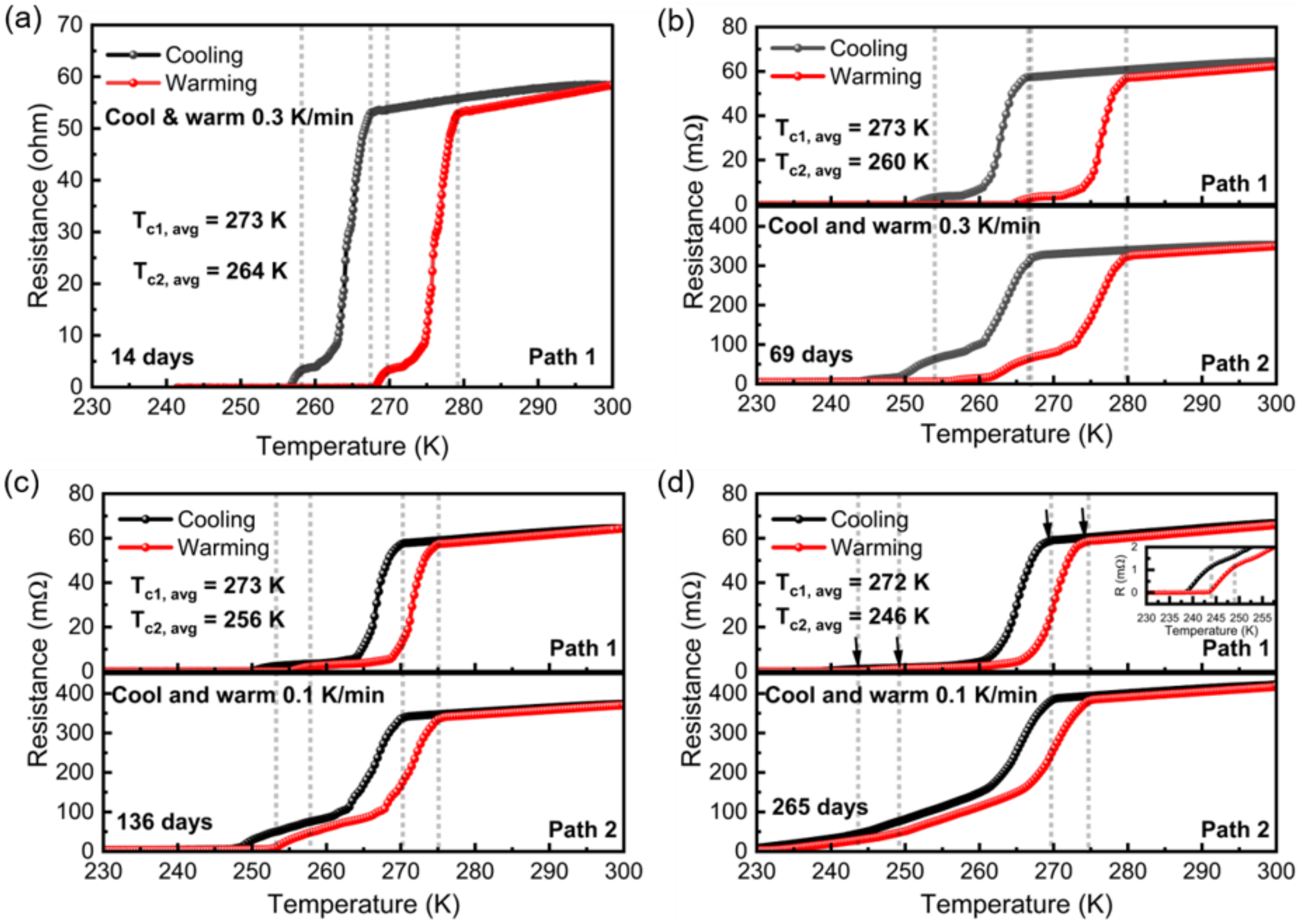

**Figure S6. Temporal evolution of the superconducting transition temperatures after synthesis.** Temperature-dependent electrical resistance measured at different times after synthesis: (a) 14, (b) 69, (c) 136, and (d) 265 days later. (a) Resistance measured upon warming along Path 1 14 days after synthesis. (b–d) Resistance measured upon cooling and warming along Path 1 (upper panels) and Path 2 (lower panels). The average transition temperatures ($T_{c1, avg}$ and $T_{c2, avg}$) were determined from the cooling and warming transition temperatures measured along Path 1. The higher transition temperature remains approximately 273 K, while the lower transition temperature gradually decreases from 264 to 246 K. The cooling and warming rates were 0.3 K $min^{-1}$ in (a, b) and 0.1 K $min^{-1}$ in (c, d).

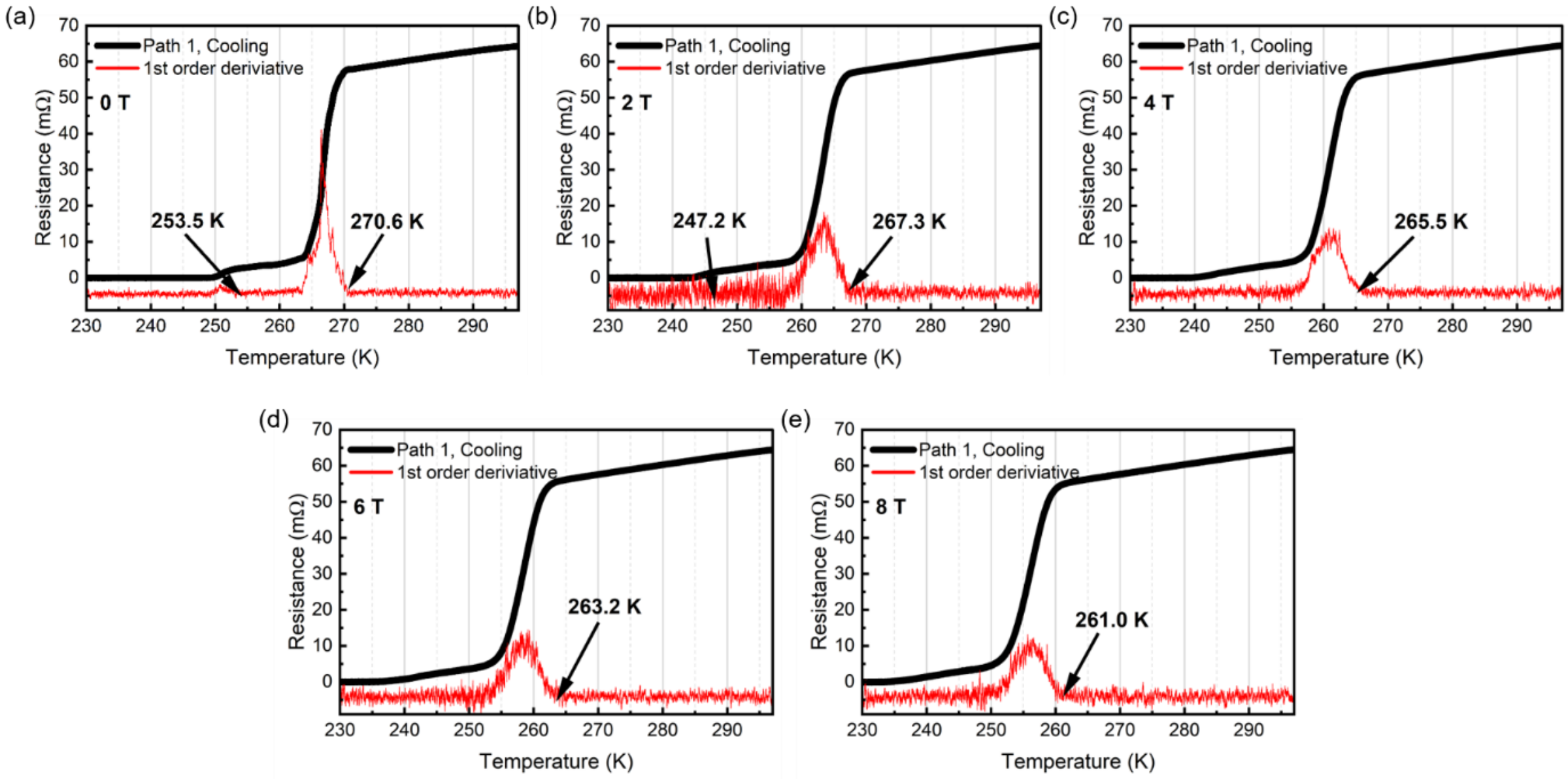

**Figure S7. Determination of superconducting transition temperatures from first-derivative analysis of the resistive data .** Temperature-dependent electrical resistance (black) and its first derivative ($dR/dT$, red) measured during cooling along Path 1 under applied magnetic fields of (a) 0 T, (b) 2 T, (c) 4 T, (d) 6 T, and (e) 8 T. The characteristic features in the first-derivative curves were used to determine the onset superconducting transition temperatures, as indicated by the arrows. Two distinct transitions are identified at 0 and 2 T, while the higher-temperature transition is tracked at 4-8 T. The systematic shift of the transition temperatures toward lower values with increasing magnetic field confirms the suppression of superconductivity under applied magnetic fields.

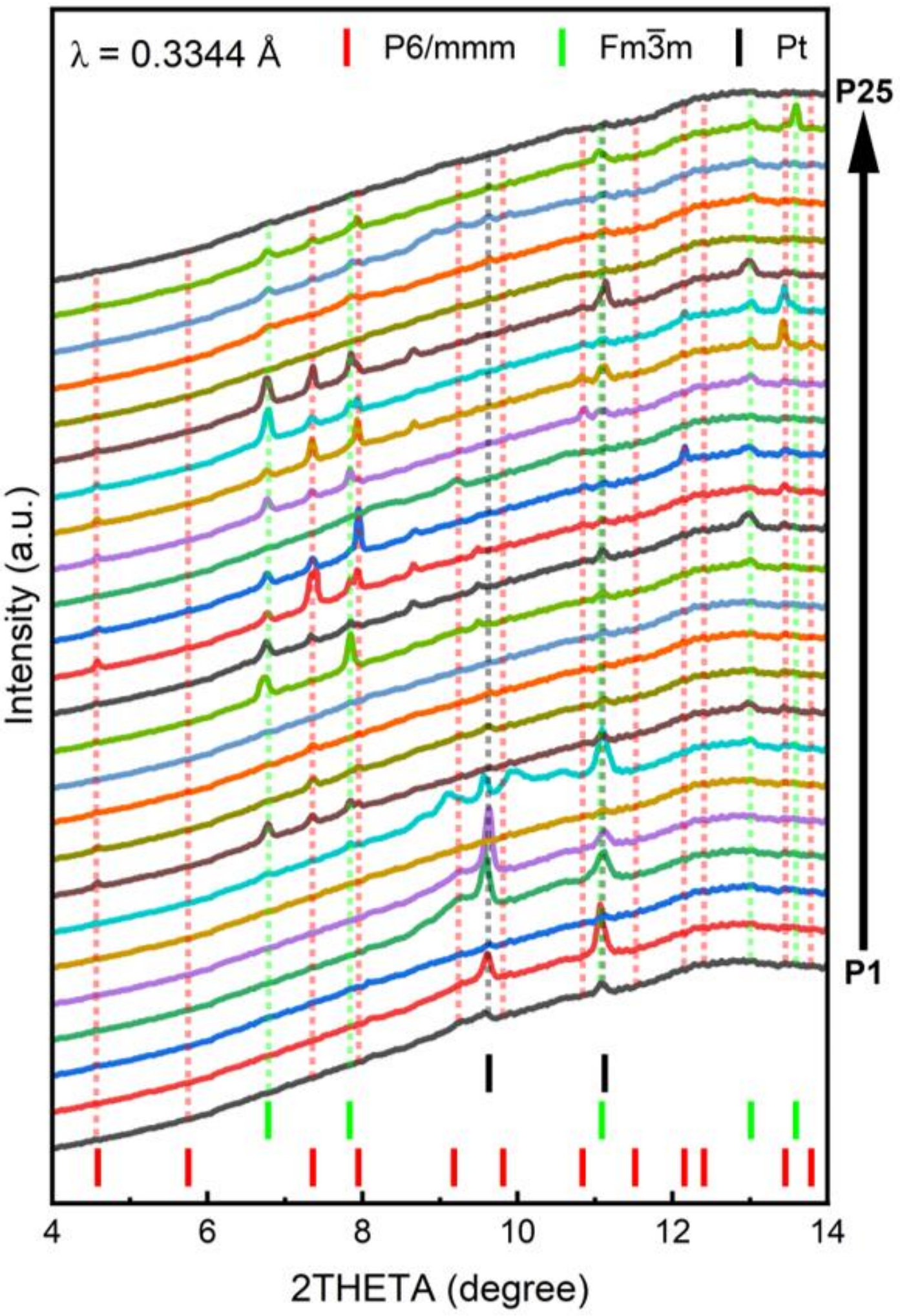

**Figure S8. Stacked XRD patterns of the La–Sc–H sample.** Stacked XRD patterns were collected 90 days after synthesis at 25 mapping positions (P1-P25) with a 5 μm step in both directions, using a wavelength of 0.3344 Å (APS-13-IDD). Red, green, and blue dashed lines and tick marks indicate the characteristic reflections of the *P6/mmm* phase, the $Fm\bar{3}m$ phase, and Pt, respectively.

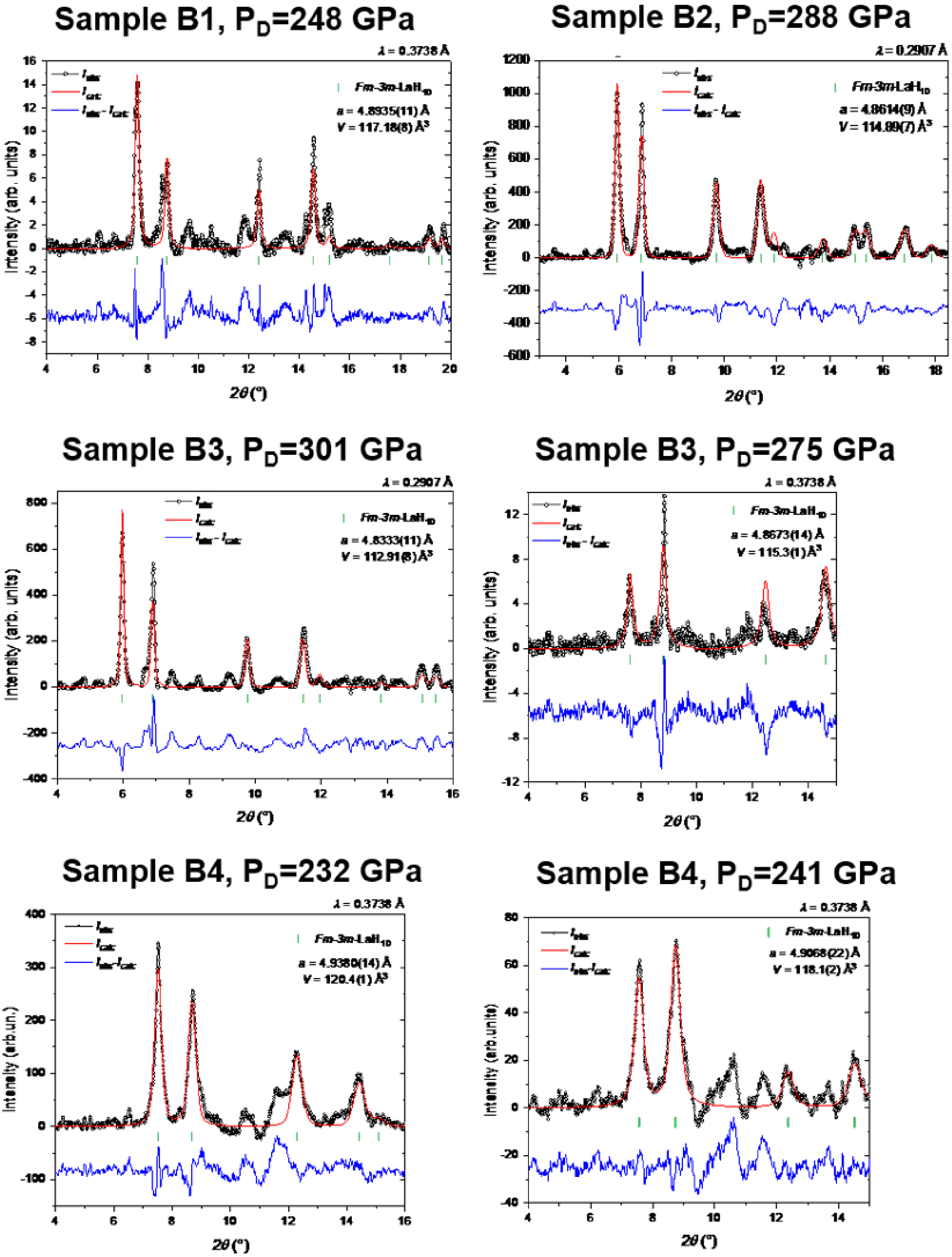

**Figure S9. Synchrotron X-ray diffraction and structural refinement of binary $LaH_{10}$ superhydrides under high pressure.** Synchrotron XRD patterns and corresponding structural refinements of three independently synthesized La–H samples, measured at different pressures

as indicated in each panel. Black symbols represent the observed diffraction intensities, red solid curves indicate the calculated profiles, and blue curves show the differences between the observed and calculated intensities. Green vertical tick marks indicate the expected Bragg reflection positions of the $Fm\bar{3}m$ phase. The major diffraction peaks are consistently described by the $Fm\bar{3}m$ $LaH_{10}$ structural model, supporting the persistence of an *fcc* metal sublattice over the investigated pressure range. However, because hydrogen atoms cannot be directly quantified from the present XRD measurements, deviations from the ideal $LaH_{10}$ stoichiometry cannot be excluded, allowing for the possible formation of nonstoichiometric $LaH_{10\pm\delta}$.

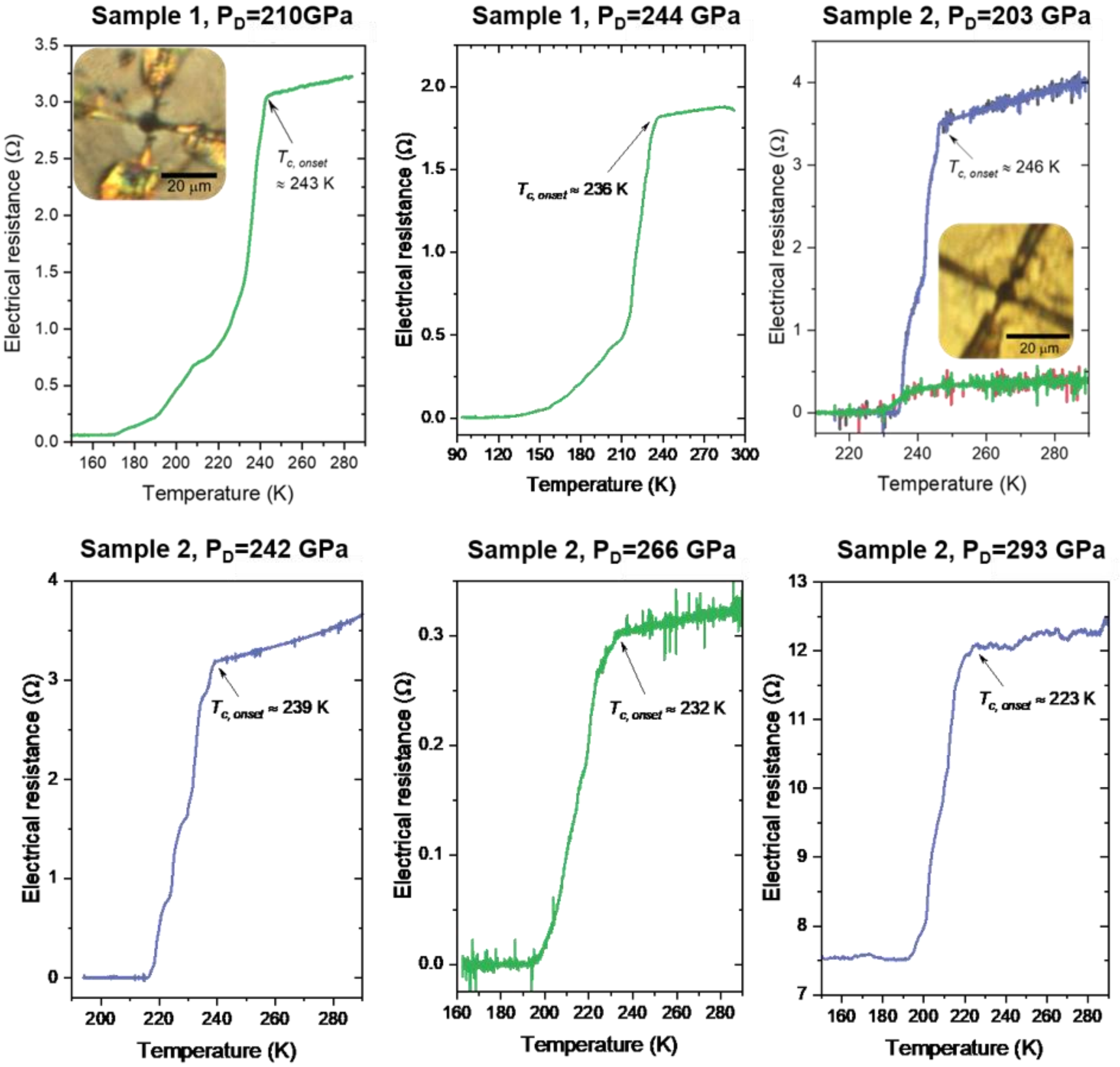

**Figure S10. Temperature dependence of the electrical resistance of binary $LaH_{10}$ under high pressure.** Temperature-dependent electrical resistance measurements of two independently synthesized La–H samples at different pressures, as indicated in each panel. Sample 1 exhibits superconducting transitions with onset temperatures of approximately 243 and 236 K at 210 and 244 GPa, respectively. Sample 2 shows superconducting transitions at approximately 246, 239, 232, and 223 K at 203, 242, 266, and 293 GPa, respectively. The insets show optical images of the corresponding samples in diamond anvil cells, with scale bars of 20 μm. These results demonstrate a systematic decrease in the superconducting transition temperature with increasing pressure in the binary La–H system.

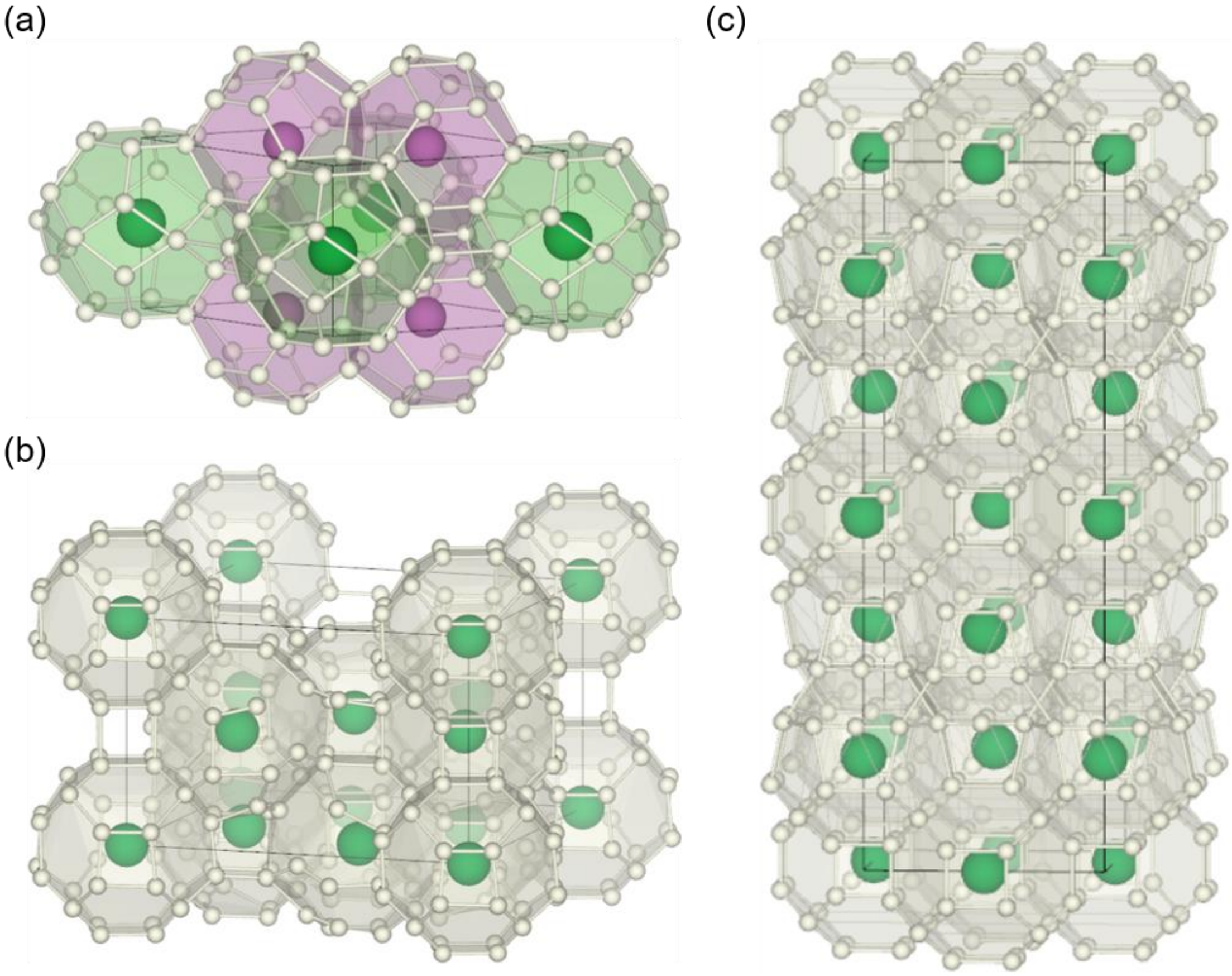

**Figure S11. Theoretically predicted crystal structures of hydrogen-rich La–Sc–H and La–H compounds at 240 GPa.** (a) $LaSc_2H_{24}$ with $P6/mmm$ symmetry, (b) $La_5H_{54}$ with $I4$ symmetry, and (c) $La_3H_{32}$ with $Fmmm$ symmetry. The corresponding energies above the convex hull are 0, 18, and 21 meV/atom, respectively. Green, purple, and white spheres represent La, Sc, and H atoms, respectively.

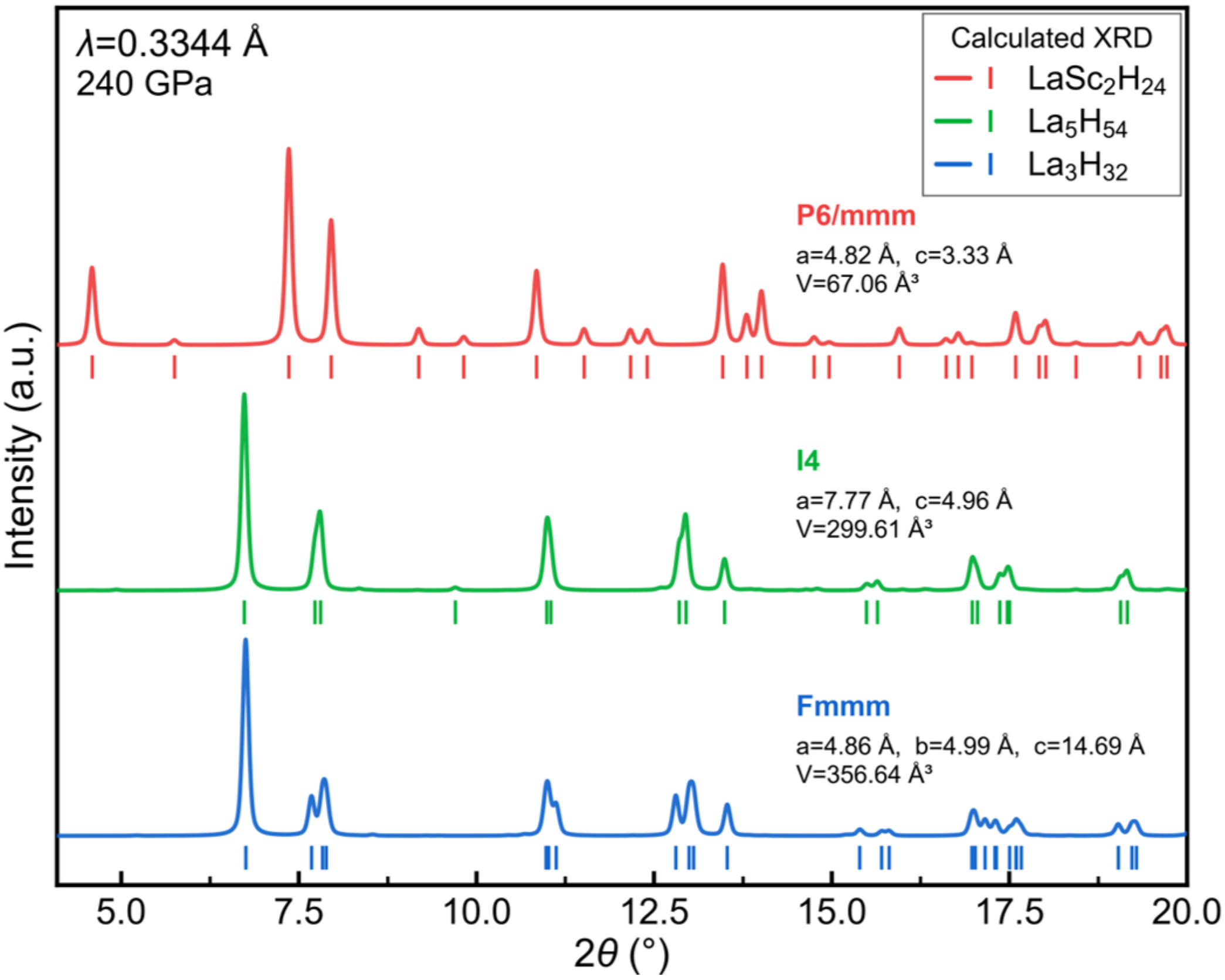

**Figure S12. Calculated X-ray diffraction patterns of the predicted hydride phases at 240 GPa.** Simulated XRD patterns ($\lambda$=0.3344 Å) for $LaSc_2H_{24}$ (*P6/mmm*, red), $La_5H_{54}$ (*I4*, green), and $La_3H_{32}$ (*Fmmm*, blue). The patterns are vertically offset for clarity, and the corresponding lattice parameters and unit-cell volumes are indicated. Vertical tick marks represent the calculated Bragg reflection positions for each phase.

# References

[1] N. Ashcroft, Physical Review Letters **92**, 187002 (2004).

[2] C. Richardson and N. Ashcroft, Physical Review Letters **78**, 118 (1997).

[3] P. Loubeyre, F. Occelli, and P. Dumas, Nature **577**, 631 (2020).

[4] J. McMinis, R. C. Clay III, D. Lee, and M. A. Morales, Physical Review Letters **114**, 105305 (2015).

[5] N. W. Ashcroft, Physical Review Letters **21**, 1748 (1968).

[6] P. B. Allen and R. Dynes, Physical Review B **12**, 905 (1975).

[7] J. A. Flores-Livas, L. Boeri, A. Sanna, G. Profeta, R. Arita, and M. Eremets, Physics Reports **856**, 1 (2020).

[8] A. Drozdov, M. Eremets, I. Troyan, V. Ksenofontov, and S. I. Shylin, Nature **525**, 73 (2015).

[9] A. Drozdov *et al.*, Nature **569**, 528 (2019).

[10] M. Somayazulu, M. Ahart, A. K. Mishra, Z. M. Geballe, M. Baldini, Y. Meng, V. V. Struzhkin, and R. J. Hemley, Physical Review Letters **122**, 027001 (2019).

[11] P. Kong *et al.*, Nature Communications **12**, 5075 (2021).

[12] I. A. Troyan *et al.*, Advanced Materials **33**, 2006832 (2021).

[13] Y. Wang, K. Wang, Y. Sun, L. Ma, Y. Wang, B. Zou, G. Liu, M. Zhou, and H. Wang, Chinese Physics B **31**, 106201 (2022).

[14] L. Ma *et al.*, Physical Review Letters **128**, 167001 (2022).

[15] Z. Li *et al.*, Nature Communications **13**, 2863 (2022).

[16] Y. Sun, J. Lv, Y. Xie, H. Liu, and Y. Ma, Physical Review Letters **123**, 097001 (2019).

[17] Z. Zhang *et al.*, Physical Review Letters **128**, 047001 (2022).

[18] J. Bi *et al.*, Nature Communications **13**, 5952 (2022).

[19] W. Zhao, X. Huang, Z. Zhang, S. Chen, M. Du, D. Duan, and T. Cui, National Science Review **11**, nwad307 (2024).

[20] X. Liang, A. Bergara, L. Wang, B. Wen, Z. Zhao, X.-F. Zhou, J. He, G. Gao, and Y. Tian, Physical Review B **99**, 100505 (2019).

[21] X.-L. He, W. Zhao, Y. Xie, A. Hermann, R. J. Hemley, H. Liu, and Y. Ma, Proceedings of the National Academy of Sciences **121**, e2401840121 (2024).

[22] Z. Wang, W. Zhao, Y. Ma, H. Liu, and Y. Ma, Physical Review B **114**, 154501

(2026).

[23] Y. Song *et al.*, arXiv preprint arXiv:2510.01273 (2025).

[24] Z. Wang, X. Zhong, G. Liu, H. Liu, and Y. Ma, Journal of the American Chemical Society (2026).

[25] D. V. Semenok *et al.*, Advanced Functional Materials **35**, 2504748 (2025).

[26] D. V. Semenok, I. A. Troyan, Z. Wu, D. Zhou, E. A. Yuzbashyan, B. L. Altshuler, and V. V. Struzhkin, arXiv preprint arXiv:2605.29985 (2026).

[27] K. Gschneidner and F. Calderwood, Journal of Phase Equilibria **3**, 93 (1982).

[28] M. I. Eremets *et al.*, Journal of Superconductivity and Novel Magnetism **35**, 965 (2022).

[29] D. Sun *et al.*, Nature Communications **12**, 6863 (2021).

[30] C. Storm, C. Roy, K. Munro, and M. McMahon, Physical Review B **110**, 024107 (2024).

[31] Y. Akahama, H. Fujihisa, and H. Kawamura, Physical Review Letters **94**, 195503 (2005).

[32] L. Wang, Z. Wu, G. Gao, and Y. Tian, Advanced Functional Materials **34**, 2411463 (2024).

[33] C. Ji *et al.*, Nature **573**, 558 (2019).

[34] Z. M. Geballe, H. Liu, A. K. Mishra, M. Ahart, M. Somayazulu, Y. Meng, M. Baldini, and R. J. Hemley, Angewandte Chemie **130**, 696 (2018).

[35] D. Laniel *et al.*, Nature Communications **13**, 6987 (2022).

[36] D. V. Semenok *et al.*, Materials Today **48**, 18 (2021).

[37] G. Huang *et al.*, Journal of Physics: Condensed Matter **36**, 075702 (2024).

[38] S. Chen, J. Guo, Y. Wang, X. Wu, W. Chen, X. Huang, and T. Cui, Physical Review B **109**, 224510 (2024).

[39] A. H. Manayil Marathamkottil *et al.*, Nature Communications **16**, 11222 (2025).

[40] C. Wang, S. Yi, and J.-H. Cho, Physical Review B **100**, 060502 (2019).

[41] H. Liu, I. I. Naumov, R. Hoffmann, N. Ashcroft, and R. J. Hemley, Proceedings of the National Academy of Sciences **114**, 6990 (2017).

[42] V. S. Minkov *et al.*, Nature Communications **17**, 8171 (2026).

[43] V. S. Minkov, S. L. Bud’ko, F. F. Balakirev, V. B. Prakapenka, S. Chariton, R. J. Husband, H.-P. Liermann, and M. I. Eremets, Nature Communications **13**, 3194 (2022).

[44] W. Chen, X. Huang, D. V. Semenok, S. Chen, D. Zhou, K. Zhang, A. R. Oganov, and T. Cui, Nature Communications **14**, 2660 (2023).

[45] D. V. Semenok *et al.*, Advanced Materials **34**, 2204038 (2022).

[46] C. Prescher and V. B. Prakapenka, High Pressure Research **35**, 223 (2015).

[47] B. H. Toby and R. B. Von Dreele, Applied Crystallography **46**, 544 (2013).

[48] M. Eremets, V. S. Minkov, P. Kong, A. Drozdov, S. Chariton, and V. Prakapenka, Nature Communications **14**, 907 (2023).

[49] M. Matsui, E. Ito, T. Katsura, D. Yamazaki, T. Yoshino, A. Yokoyama, and K.-i. Funakoshi, Journal of Applied Physics **105** (2009).